\documentclass[sigconf]{acmart}
\setcopyright{none}                
\renewcommand\footnotetextcopyrightpermission[1]{} 
\acmDOI{}
\acmISBN{}
\acmConference{}{}{}      
\usepackage{microtype}
\usepackage{graphicx}
\usepackage{subcaption}
\usepackage{enumitem}
\usepackage{mathtools}
\usepackage{amsthm}
\usepackage{tabularx}
\usepackage{multirow}
\usepackage{array}
\usepackage{graphicx}
\usepackage{ulem} 
\usepackage{algorithm,algorithmic}
\usepackage{amsmath,booktabs,makecell,siunitx}
\usepackage{hyperref}
\usepackage[capitalize,noabbrev]{cleveref}
\newcommand{\system}{\textsc{Syntheto}}

\definecolor{ReviewInk}{HTML}{9B5C0A}
\definecolor{SourceColor}{HTML}{3577AD}
\definecolor{EnricherColor}{HTML}{16857A}
\definecolor{GeneratorColor}{HTML}{D6A03C}

\theoremstyle{plain}
\newtheorem{theorem}{Theorem}[section]
\newtheorem{proposition}[theorem]{Proposition}
\newtheorem{lemma}[theorem]{Lemma}

\theoremstyle{definition}
\newtheorem{definition}[theorem]{Definition}

\theoremstyle{remark}

\crefname{proposition}{Prop.}{Props.}
\crefname{lemma}{Lem.}{Lems.}
\crefname{section}{\S}{\S\S}
\Crefname{section}{\S}{\S\S}
\crefname{subsection}{\S}{\S\S}
\Crefname{subsection}{\S}{\S\S}
\crefname{subsubsection}{\S}{\S\S}
\Crefname{subsubsection}{\S}{\S\S}
\crefname{equation}{Eq.}{Eqs.}
\Crefname{equation}{Eq.}{Eqs.}
\crefformat{equation}{Eq.~#2#1#3}
\Crefformat{equation}{Eq.~#2#1#3}

\title{Synth$\varepsilon$to: Optimizing the Utility of Differentially Private Synthetic Text with Pipeline Search}

\author{%
Anamika Lochab$^1$,
Sheshera Mysore$^2$,
Maks Cegielski-Johnson$^2$,
Sydney Graham$^2$,
Ruqi Zhang$^1$,
Zinan Lin$^2$,
Sihao Chen$^2$,
Longqi Yang$^2$
}

\affiliation{%
  \institution{$^1$Purdue University \quad $^2$Microsoft}
  \country{USA}
}

\renewcommand{\shortauthors}{}

\begin{document}

\begin{abstract}
Differentially private (DP) synthetic text enables data sharing and LLM development on private data while providing a formal privacy guarantee to data owners. A rich line of work has developed algorithms for DP computations and data synthesis, and practitioners carefully construct data synthesis pipelines to maximize the utility of synthesized data while satisfying a ``privacy budget''. Expectedly, no single synthesis method results in the best data for the diverse applications and domains practitioners target. The need for careful design and bespoke improvement of data synthesis pipelines limits the uptake of DP synthetic data that optimizes utility while ensuring privacy. We tackle this by introducing \system, a framework that composes existing DP text-synthesis methods into data synthesis pipelines, calibrates every pipeline to the practitioner's privacy budget with tight end-to-end accounting, and privately searches for the pipeline best suited to the practitioner's corpus and utility objective. In empirical evaluations on WildChat (user--chatbot conversations), QMSum (meeting transcripts), and PubMed (biomedical abstracts), the strongest baseline pipelines differ across datasets and privacy budgets. In all settings, \system~ automatically finds the best data synthesis pipelines and achieves the highest utility, improving on the strongest baseline by up to $19.9\%$ of utility.
\end{abstract}



\maketitle
\section{Introduction}

Web platforms hold large corpora of text from user interactions, such as
conversations, documents, and search queries, that researchers and practitioners  need in order to study usage, audit platform
behavior, and build new applications
\citep{zhao2024wildchat,socialscienceone2020facebook}. Sharing such private corpora, or training on them, can expose users' sensitive information
\citep{barbaro2006aol,carlini2021extracting}, so access to private datasets is limited.
Differentially private (DP) synthetic data aims to mitigate these risks by generating a synthetic corpus similar to the private corpus under a formal guarantee that limits the influence of individual records or users on generated data \cite{gadotti2024anonymization}. Therefore, DP has been used by web platforms to share protected data
\citep{wikimedia2023dp,socialscienceone2020facebook} and, train production models like Google's Gboard \citep{google2024gboard}, and to build
synthetic data services \citep{nvidia_safesynth}. DP ensures privacy primarily through careful addition of noise to computations, this affects the accuracy of those computations, and in the case of synthetic data, its quality \citep{nvidia_safesynth}. Therefore achieving high utility under a given privacy budget is a key challenge of DP data synthesis \citep{hu_sok,lin2024differentially,xie2024differentially,lin2025differentially,tran2026differentially}.

\begin{figure*}[t]
    \centering
    \includegraphics[width=\textwidth]{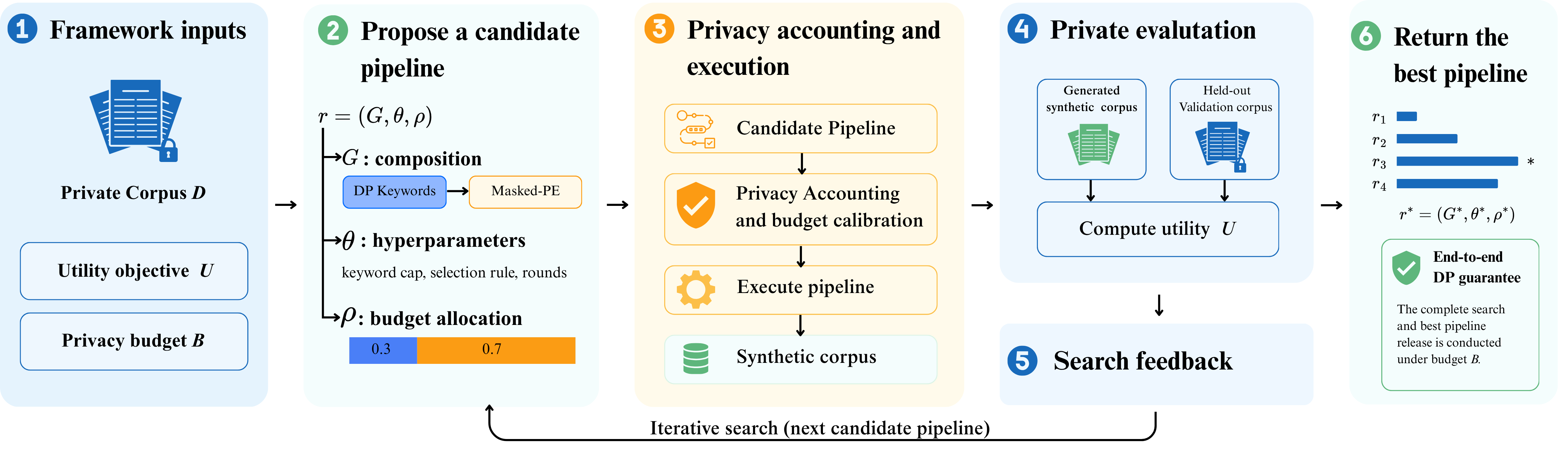}
\caption{\textbf{Utility-driven private pipeline search in \system.}
The framework jointly selects methods, hyperparameters, and
budget allocations to tailor DP text synthesis to practitioner's corpus
and objective. After $K$ trials, \system\ returns the best-scoring
evaluated pipeline and its synthetic corpus, with a privacy
guarantee covering the complete search and release.}
\label{fig:overview}
\end{figure*}

With the rise of LLM based synthetic data generation, a growing body of work \citep{yue-etal-2023-synthetic,Yu2021DifferentiallyPF,Kim2021DifferentiallyPN,Nagesh2025PrivateTG,xie2024differentially,wang2026struct} generates DP synthetic text by extracting privatized signals from a target corpus and using them to guide LLM based generation. DP keyword, $n$-gram, and keyphrase methods extract  privatized words and phrases to guide
LLM based data generation through model prompts \citep{Kim2021DifferentiallyPN,Nagesh2025PrivateTG}, while Private Evolution iteratively selects between alternate generations using privatized
feedback from the target corpus \citep{xie2024differentially}. The effectiveness of different synthesis methods and the choice of signal depends on the private corpus, the privacy budget, and the utility objective. 
Further, how privacy budget, $\varepsilon$, is traded off across stages of a synthesis pipeline also determines its utility. For example, a pipeline  combining DP keyword extraction with Private Evolution, would need to trade off $\varepsilon$ between the two stages. Therefore adapting a data synthesis pipeline to an application requires deciding which methods to use in a synthesis pipeline, how to set their hyperparameters, and how to divide the privacy budget among them. In this paper, we aim to automatically find the best data synthesis pipeline by searching the large space of pipelines spanning method compositions, hyperparameter settings, and privacy budget allocations (Figure \ref{fig:overview}). Furthermore, searching over candidate pipelines also consumes privacy budget, therefore we propose privatized search approaches for optimizing DP text-synthesis pipelines.


We introduce \system\, a modular framework for building, and selecting DP text-synthesis pipelines. \system\ integrates existing methods as configurable building blocks and finds the pipeline best suited to practitioners corpus and utility objective. In our experiments use both prompted LLMs and Bayesian Optimization to efficiently search over pipeline candidates in the space of method compositions, hyperparameters, and privacy budget allocations. To ensure that the cost of the search is included in part of the privacy budget \system\ uses randomized private selection \citep{liu2019private,papernot2022hyperparameter}, and \system\ automatically calibrates the private operations in a pipeline with tight end-to-end privacy accounting using Gaussian DP \cite{dong2019gaussiandifferentialprivacy}. In experiments, we find that that \system\ finds pipelines that achieve higher utility than strong baseline pipelines run with the same budget.

We compare \system\ with existing DP synthesis methods on WildChat, QMSum, and PubMed, three corpora that differ in domain and structure. We find that the pipelines selected by \system\ achieve the highest utility across different overall budgets and utility objectives, improving on the strongest baseline by $8.9$--$12.7\%$ on PubMed, $6.5$--$8.1\%$ on QMSum, and $2.8$--$19.9\%$ on WildChat. Therefore, our contributions are:
    (1) \textbf{Configurable DP text-synthesis pipelines.}
    We develop \system, a framework that supports the composition and configuration of existing synthesis methods, with automatic privacy accounting for their joint execution.
    (2) \textbf{Automatic selection under an end-to-end privacy budget.}
    We provide procedures for jointly searching pipeline compositions, hyperparameters, and budget allocations, with a privacy guarantee covering candidate execution, private utility evaluation, and final selection.
   (3) \textbf{An empirical study of pipeline design and private search} across three representative datasets.

\section{Related Work}
\label{sec:related-work}
\textit{(Non-DP) Synthetic data.}
Public data for training and evaluating LLMs is limited
\citep{run_out_of_data}, and recent work addresses this with synthetic data that is iteratively refined using feedback on its utility for a task \citep{kim2026data,feng2026data,kulikov2026autodata}. This line of work however does not aim to retain the characteristics of private datasets or face the associated privacy-utility trade-offs.

\textit{DP text synthesis methods.}
DP synthesis instead generates synthetic data from private corpora \citep{yue-etal-2023-synthetic,xie2024differentially}. One-shot
methods release DP $n$-grams as reusable candidate phrases
\citep{Kim2021DifferentiallyPN} or sample keyphrases from a DP distribution and use them to prompt an LLM to generate textual data
\citep{Nagesh2025PrivateTG}. Iterative methods such as Aug-PE use private aggregate feedback to progressively improve generated text
\citep{xie2024differentially}, while DP-RFT uses privatized votes as rewards for reinforcement fine-tuning \citep{xu2026dprftlearninggeneratesynthetic}. MAPLE and DPGA further compose DP metadata extraction with Private Evolution to improve the initialization of the synthetic distribution \citep{chien2026maplemetadataaugmentedprivate,sun-etal-2025-dpga}. Each of these fixes a synthesis process in advance; we instead search over which methods to compose, how to configure them, and how to allocate the privacy budget, to optimize a practitioner-specified utility objective.

Another class of methods directly \textit{fine-tunes} a generative model on private examples
\citep{yue-etal-2023-synthetic,Yu2021DifferentiallyPF}, and later work supplements it with separately extracted privatized features to condition generation \citep{Tan2025SynthesizingPT,Hu2025ACTGARLDP}. Private-prediction methods instead protect data-dependent \textit{decoding} decisions \citep{amin-etal-2024-private,Vinod2025InvisibleInkHA,tang2024privacy}, at the cost of privacy loss that grows with sequence length. Both fine-tuning and decoding require privileged model access (e.g. weights and next-token logits), and a trusted environment in which the model processes the raw private corpus, limiting their use with API-only models \citep{xie2024differentially, chien2026maplemetadataaugmentedprivate}. \system\ remains complementary to fine-tuning or decoding based methods.

\textit{Modular DP frameworks.}
Prior work in DP has also explored domains specific programming languages and frameworks for constructing DP
programs and verifying their privacy guarantees. PINQ
provides a query interface with automatic runtime privacy enforcement
\citep{10.1145/1559845.1559850}, while Fuzz, DFuzz, and Duet use type-based analyses to establish privacy guarantees for programs written in their respective languages \citep{10.1145/1863543.1863568,10.1145/2429069.2429113,10.1145/3360598}.
Ektelo allows practitioners to compose DP algorithms for counting queries over tabular
data from reusable operators and tracks the privacy cost of each measurement \citep{10.1145/3183713.3196921}. DPImageBench implements DP image-synthesis methods in a common interface and shows that combining techniques across methods does not always improve utility \citep{gong2025dpimagebench}.
Recent work of \citet{ganev2026tight} provides tight end-to-end accounting for synthetic-data pipelines that combine different mechanisms, given fixed weights for dividing the privacy budget. In all of these works, the practitioners specify a pipeline and the framework executes and enforces its privacy. Instead, \system\ searches over alternative pipelines for high utility, and provides a framework for composing existing DP text-synthesis methods into
pipelines.

\textit{Private tuning and selection.}
Obtaining high utility from a DP synthesis pipeline requires multiple runs to tune its hyperparameters, and since each run accesses the private data, the tuning itself consumes privacy budget. \citet{liu2019private} and \citet{papernot2022hyperparameter} bound the privacy cost of optimization by randomizing the number of private trials and releasing the best result and  DP-HyPO \citep{wang2023dphypoadaptiveprivatehyperparameter} further extends the works to adaptive tuning under pure DP. \citet{koskela2023practical} reduce the cost by tuning on a random subset of the data. These works tune the hyperparameters of a single fixed method. \system\ leverages these methods and also searches over which methods to compose and how to divide the budget among them. To our knowledge, \system\ is the first framework that searches over complete data pipelines privately for high utility.
\section{Preliminaries}

\subsection{Differential Privacy }
\label{sec:preliminaries}

Differential privacy (DP) bounds how much any single record can influence the output of a randomized mechanism, making it difficult for an observer to determine whether a particular record was included in the private corpus or not \citep{dwork2006calibration}.
Let $\mathcal{X}$ be the document space and $D\in\mathcal X^*$ a corpus. We treat each document as a record and use add-or-remove adjacency: two corpora $D$ and $D'$, denoted $D\simeq D'$, are neighboring if one can be obtained from the other by adding or removing one document.  

A randomized mechanism $\mathcal M:\mathcal X^*\to\mathcal Y$ is a computation on corpus $D$ whose output is randomized by adding noise 
\citep{dwork2006calibration,dwork2014foundation}.
\begin{definition}[Differential Privacy \citep{dwork2014foundation}]
 \label[definition]{def:dp}
A randomized mechanism
$\mathcal{M}:\mathcal{X}^{*}\rightarrow\mathcal{Y}$ is
$(\varepsilon,\delta)$-differentially private if, for every pair of
neighboring corpora $D\simeq D'$ and every measurable set
$E\subseteq\mathcal{Y}$,
\[
\Pr\!\left[\mathcal{M}(D)\in E\right]
\leq
e^{\varepsilon}
\Pr\!\left[\mathcal{M}(D')\in E\right]
+\delta.
\]
\end{definition}

The parameter $\varepsilon$ quantifies the privacy loss. Smaller values provide stronger privacy, achieved by adding more noise, whereas larger values allow the output to depend more strongly on an individual document. The parameter $\delta$ allows a small additive relaxation of the guarantee and is interpreted as accounting for a small failure probability. It is chosen to be negligible relative to the corpus size \citep{dwork2014foundation}. The privacy guarantee extends to any computation that uses only the mechanism's output and public information, which incurs no additional privacy loss, under DP post-processing property \citep{dwork2014foundation}.

\subsection{Gaussian Differential Privacy}
\label{sec:privacy_of_GDP}

\subsubsection*{\textbf{Gaussian mechanism.}}

Let $f:\mathcal X^*\to\mathbb R^d$ be a function that extracts information from
the corpus. To privatize $f$, the noise must mask the change that adding or
removing a single document can cause in $f(D)$, which is measured by the
$\ell_2$-sensitivity \citep{dwork2006calibration}
\[
\Delta_2(f)=\max_{D\simeq D'}\left\|f(D)-f(D')\right\|_2 .
\]
Gaussian mechanisms privatize $f$ by adding Gaussian noise proportional to this sensitivity,
\begin{equation}
\begin{aligned}
&\mathcal M(D)=f(D)+Z,\qquad Z\sim\mathcal N(0,\sigma^2 I_d),\qquad\sigma=\frac{\Delta_2(f)}{\mu} ,
\end{aligned}
\label{eq:gdp-noise}
\end{equation}
where $\mu$ is the privacy parameter of Gaussian differential privacy (GDP) and $I_d$ is the $d\times d$ identity, so $Z$ is spherical Gaussian noise with standard deviation $\sigma$.  The mechanism satisfies $\mu$-GDP \citep{dong2019gaussiandifferentialprivacy}, and a larger standard deviation $\sigma$ relative to the sensitivity
$\Delta_2(f)$ gives a smaller $\mu$ and stronger privacy.

\subsubsection*{\textbf{Conversion to $(\varepsilon,\delta)$-DP}}
A $\mu$-GDP guarantee can be converted into the standard
$(\varepsilon,\delta)$-DP form (\cref{def:dp}). Specifically, a $\mu$-GDP
mechanism is $(\varepsilon,\delta(\varepsilon;\mu))$-DP for every
$\varepsilon\ge0$, where
\begin{equation}
\delta(\varepsilon;\mu)
=\Phi\Bigl(-\frac{\varepsilon}{\mu}+\frac{\mu}{2}\Bigr)
-e^{\varepsilon}\,\Phi\Bigl(-\frac{\varepsilon}{\mu}-\frac{\mu}{2}\Bigr)
\label{eq:gdp-conversion}
\end{equation}
and $\Phi$ is the standard normal cumulative distribution function
\citep{Balle2018ImprovingTG,dong2019gaussiandifferentialprivacy}. Conversely, a budget $(\varepsilon,\delta)$ determines $\mu$ as the solution of $\delta(\varepsilon;\mu)=\delta$, which is computed numerically.

\subsubsection*{\textbf{Composition.}}
\label{sec:privacy_of_GDP_composition}
When several Gaussian mechanisms access the same corpus, as our pipelines do, their privacy losses must be accounted for jointly. In GDP, if mechanism $i$ satisfies $\mu_i$-GDP,
their composition satisfies \citep{dong2019gaussiandifferentialprivacy}
$\sqrt{\textstyle\sum_i\mu_i^2}\text{-GDP}.$
If each mechanism is instead accounted for as $(\varepsilon_i,\delta_i)$-DP,
basic composition \citep{dwork2014foundation} gives
$\bigl(\textstyle\sum_i\varepsilon_i,\ \sum_i\delta_i\bigr)\text{-DP},$
which overstates the privacy loss of Gaussian mechanisms \citep{dong2019gaussiandifferentialprivacy,liu2022identification} and, under a fixed
budget, leads to more noise in each mechanism. We therefore compose our DP  text syntheses pipelines in GDP and convert the total $\mu$ to $(\varepsilon,\delta)$-DP 
(\cref{eq:gdp-conversion}).

\section{Synth$\varepsilon$to}

We introduce \system, a framework for building, evaluating, and selecting LLM-powered DP text-synthesis pipelines. A pipeline extracts information from a private corpus through one or more private operation and uses it to generate a synthetic corpus. The utility of this corpus depends on three choices: which operations the pipeline uses, how to set each operation's hyperparameters, and how a given privacy budget is divided among them. \system\ exposes these choices as parameters of a pipeline. \system\ can search over them for the pipeline with the highest utility under a practitioner-specified objective for the private corpus (\cref{fig:overview}).
We build \system\ around two design objectives:

\begin{enumerate}

\item \textbf{Modular composition.}
Provide a common library of DP synthesis methods that practitioners can apply individually or combine into pipelines to capture complementary aspects of the private data.

\item \textbf{Automatic private pipeline selection.}
Search for a high-utility pipeline for the practitioner's data and objective, such that the complete search satisfies the practitioner's privacy budget (\cref{sec:pipeline-search}).

\end{enumerate}

To support these objectives, \system\ comprises four modules.
The \textbf{Operation Library} implements existing synthesis methods categorized into three roles: sources, enrichers, and generators (\cref{sec:component-library}). \textbf{Pipeline Composition and Execution} composes operations and executes the resulting pipelines (\cref{sec:pipelines}). \textbf{Pipeline
Search} selects a pipeline for the practitioner's corpus and utility objective, with a privacy guarantee that covers the complete search (\cref{sec:pipeline-search}). \textbf{Privacy Accounting} calibrates each pipeline to satisfy its assigned privacy budget (\cref{sec:pipeline-accounting}). Together, these modules make the synthesis pipeline the object of utility-driven search under an end-to-end privacy guarantee, to obtain a high-utility synthesis pipeline tailored to a given corpus.
\begin{table*}[t]
\centering\small
\setlength{\tabcolsep}{4pt}
\caption{The three operation roles. A source turns information extracted from the corpus into a set of prompts, an enricher adds information to an existing set of prompts, and a generator produces the synthetic corpus from a set of prompts. A pipeline combines a source, an optional enricher, and a generator.}
\label{tab:roles}
\begin{tabular}{@{}p{.10\textwidth}p{.16\textwidth}p{.40\textwidth}p{.30\textwidth}@{}}
\toprule
\textbf{Role} & \textbf{Artifact I/O} & \textbf{Function} &
\textbf{Private access} \\
\midrule
Source &
$\varnothing\rightarrow$ Prompts &
Extracts corpus content, the words, phrases, or topics that occur, and renders
it as prompts that steer generation &
Reads the corpus; releases a privatized summary of its content \\
\addlinespace
Enricher &
Prompts $\rightarrow$ Prompts &
Extracts document structure and appends it to existing prompts as additional
conditioning &
Reads the corpus; releases a privatized summary of its structure \\
\addlinespace
Generator &
Prompts $\rightarrow$ Corpus &
Emits the synthetic corpus, either directly from the prompts or by iteratively
refining candidates &
Privatized comparisons against private documents
to refine synthetic corpus \\
\bottomrule
\end{tabular}
\end{table*}
\subsection{Operations Library}
\label{sec:component-library}
We first organize DP text-synthesis methods, largely drawn from prior work, into a library $\mathcal L$ of operations (\cref{tab:operations}). We categorize these operations  based on how each method extracts and processes a privatized signal from the private corpus to generate a synthetic corpus. We therefore define three roles (\cref{tab:roles}):

\begin{itemize}
\item A \textbf{source} extracts a content signal, such as frequent keywords, $n$-grams, or keyphrases,
and turns it into a set of generation prompts.
\item An \textbf{enricher} adds complementary information, such as document structure, to an existing prompt set. 
\item A \textbf{generator} produces the synthetic corpus from a prompt set provided to an LLM generator, either directly or through an iterative procedure that  refines candidate texts.
\end{itemize}

Operations can be combined across roles to form a DP synthesis pipeline. Each operation specifies its hyperparameters and whether it accesses the
private corpus and therefore incurs a privacy cost.  Appendix \ref{app:tool_library_details} describes each operation in detail.

\subsection{Pipeline Composition and Execution}
\label{sec:pipelines}

Let $B=(\varepsilon,\delta)$ denote the privacy budget. In \system, we parameterize a pipeline as
\[r=(G,\theta,\rho),\]
where $G=(t_1,\ldots,t_\ell)$ is a sequence of operations ordered as a source, an optional enricher, and a generator; $\theta\in\prod_{t\in G}\Theta_t$ specifies the hyperparameters of each operation in $G$; and $\rho$ assigns each private operation $t\in G$ a share $\rho_t\ge0$ of the budget, with $\sum_t\rho_t=1$, so that operation $t$ receives  $\varepsilon_t=\rho_t\,\varepsilon$ budget. We denote the set of all such pipelines by $\mathcal R$.

For example, the pipeline $G=(\text{DP keywords},\text{Masked-PE})$ extracts privatized keywords that capture the corpus topics, generates an initial synthetic corpus from them, and refines it with masked Private Evolution \citep{xie2024differentially}. Its hyperparameters include the number of keywords each private document
contributes and, for Masked-PE, the number of refinement rounds and whether
candidates are selected by probability or by rank. The allocation
$\rho=(0.3,0.7)$ assigns $30\%$ of $\varepsilon$ to keyword extraction and
$70\%$ to Masked-PE.

Given a pipeline $r=(G,\theta,\rho)$ and a budget $B$, the accountant
(\cref{sec:pipeline-accounting}) calibrates the noise of each private operation before execution.  The operations of $G$ are then executed sequentially, each passing its output to the next. We write $\mathcal M_{r,B}$ for the fully specified DP synthesis pipeline and $S=\mathcal M_{r,B}(D)$ for the  synthetic corpus.

\subsection{Private Pipeline Search}
\label{sec:pipeline-search}

The most effective composition of DP operations differs from one dataset to another. Finding a high-utility pipeline for a given dataset therefore requires searching over compositions, hyperparameter settings, and budget allocations, a space that grows combinatorially with these choices. In our experiments this search space spans $163{,}928$ pipelines, too many to evaluate exhaustively. The search further needs to evaluate candidate pipelines in this space on the private corpus, and each evaluation consumes privacy budget and requires expensive LLM-based data synthesis. Exploring more candidates improves the likelihood of finding a high-utility pipeline, but each additional candidate adds to the privacy cost of the search. \system\ automates this search while keeping its entire privacy cost within the budget $B$. It supports 3 search procedures, which differ in how efficiently they
spend the budget, using tighter privacy accounting to maximize utility.

\subsubsection{Search Setup}
The practitioner provides the private corpus $D$, a private validation corpus $V$ disjoint from $D$, a utility objective $U$, and a privacy budget
$B=(\varepsilon,\delta)$. The search draws candidates from the space
$\mathcal R$ of compositions, hyperparameters, and budget allocations, and aims
to find the pipeline whose synthetic corpus has the highest utility,
\[
r^\star=\arg\max_{r\in\mathcal R}\; U\bigl(\mathcal M_{r,B}(D);V\bigr).
\]
Each candidate execution on the private corpus consumes privacy budget, so running every candidate with the full budget $B$ would make the search exceed $B$. The search therefore runs each of its $K$ candidates $r_1,\ldots,r_K$ with a smaller per-candidate budget $B_c=(\varepsilon_c,\delta_c)$ so that the total privacy cost of the search stays within $B$. Within each candidate $r_j$, the accountant (\cref{sec:pipeline-accounting}) divides the budget $B_c$ among its operations according to its allocation $\rho$ and
calibrates their noise. The candidate then produces the synthetic corpus
$S_j=\mathcal M_{r_j,B_c}(D)$, which is scored against $\widetilde V$, a DP summary of the private validation corpus $V$, to guide the search (\cref{sec:private-utility}),
$
z_j =U\bigl(S_j;\widetilde V\bigr).
$ \system\ returns the candidate with the highest
score (\cref{alg:fixed-search}), $(r_{j^\star},S_{j^\star})$, where
\[
j^\star=\arg\max_{j\le K}\, z_j.
\]

\subsubsection{Search Procedures and Their Privacy Accounting}
The following three search procedures differ in the rate at which the privacy cost of the search grows with the number of candidates, which determines the budget $B_c$ each candidate receives under $B$, and thus how efficiently they use the budget to find a high-utility pipeline. \Cref{alg:fixed-search} gives Fixed-count search and \cref{alg:search} gives the Independent and Adaptive randomized search procedures.

\begin{algorithm}[t]
\caption{Fixed-count pipeline search.}
\label{alg:fixed-search}
\begin{algorithmic}[1]
\REQUIRE private corpus $D$, validation summary $\widetilde V$, budget $B$,
  number of candidates $K$
\STATE Split $B$ equally among the $K$ candidates
\STATE $h_1\gets\varnothing$ \COMMENT{history of candidates and utility scores}
\FOR{$j = 1, \dots, K$}
  \STATE Propose a pipeline $r_j$ from $h_j$ \COMMENT{BO or LLM}
  \STATE Run $r_j$ on $D$ to obtain a synthetic corpus $S_j$
  \STATE Compute the utility of $S_j$ on $\widetilde V$
\ENDFOR
\RETURN the pipeline and synthetic corpus with the highest utility score
\end{algorithmic}
\end{algorithm}

\subsubsection*{\textbf{Fixed-count search.}}
The simplest approach evaluates a fixed number of candidates $K$ and accounts for every candidate execution. Under GDP, $K$ candidates that each satisfy $\mu_c$-GDP together satisfy $\sqrt{K}\,\mu_c$-GDP 
\citep{dong2019gaussiandifferentialprivacy}, so each candidate therefore receives
\begin{equation}
\mu_c=\mu/\sqrt K ,
\label{eq:fixed-search-budget}
\end{equation}
where $\mu$ is the Gaussian budget of a single pipeline under $B$ (\cref{eq:gdp-conversion}); $\delta$ is divided equally among the $K$ candidates. The search accounts for the privacy cost of releasing all $K$ candidate outputs, so fixed-count search is adaptive and uses the utility observed for earlier candidates to propose promising subsequent ones. We consider two ways of proposing candidates:
\begin{enumerate}
    \item \textbf{Bayesian optimization.} A Gaussian process \citep{practicalbo} fitted to the history $h_j$ of evaluated candidates models the utility $z(r)$ of each pipeline, and the next candidate is drawn by Thompson sampling \citep{Russo2017ATO}
\[
r_j\sim\pi^{\mathrm{BO}}_j(r\mid h_j)
=\Pr_{\tilde z}\Bigl[r=\arg\max_{r'\in\mathcal R}\tilde z(r')\Bigr],
\]
where $\tilde z$ is a draw from the posterior.
\item \textbf{LLM.} A language model is given a description of the operations and the history $h_j$ of evaluated candidates and their scores, and proposes the next candidate \citep{llm_opt,hypo_usinglargelanguagemodels}. We use GPT-5.4-mini as the proposer, and the prompts will be released with our code.
\end{enumerate}
Each candidate's budget, however, shrinks as $K$ is raised, because this
accounting does not exploit tighter bounds of private selection, which
releases only the selected candidate's output, as we do next.

\subsubsection*{\textbf{Independent randomized search.}}
Independent search bounds the privacy cost of the search more tightly by releasing only the best candidate, following randomized private selection \citep{liu2019private,papernot2022hyperparameter,koskela2024privacyprofilesprivateselection}. \citet{liu2019private} show that when the number of candidates is drawn at random from a geometric distribution, the privacy cost of the search is bounded independently of the expected number of candidates. \citet{papernot2022hyperparameter} generalize
this result to a number of candidates drawn from a truncated negative binomial distribution, which allows a finer trade-off between the number of candidates evaluated in search and the privacy cost.

Independent randomized search first draws the number of candidates $K\ge1$ from the truncated negative binomial distribution (TNB) \citep{papernot2022hyperparameter}with parameters $\eta>-1$ and $\gamma\in(0,1)$,
\begin{equation}
\Pr[K=k]
=\frac{(1-\gamma)^k}{\gamma^{-\eta}-1}
\prod_{\ell=0}^{k-1}\frac{\ell+\eta}{\ell+1},
\qquad k=1,2,\ldots,
\label{eq:tnb}
\end{equation}
where $\gamma$ sets the expected number of candidates $m=\mathbb E[K]$ and $\eta$ sets the spread of $K$ around it (\cref{app:tnb}). It then samples each candidate from a fixed proposal distribution $\pi_0$ that is uniform over compositions, executes it on the private corpus under the per-candidate budget $B_c$, and releases the highest-scoring candidate.

\citet{koskela2024privacyprofilesprivateselection} bound the privacy cost of this search in approximate DP. If each candidate is $(\varepsilon_c,\delta_c)$-DP and $m=\mathbb E[K]$, the complete search is $(\varepsilon,\delta)$-DP with
\begin{equation}
\varepsilon
=\varepsilon_c+(\eta+1)\log\Bigl(e^{\varepsilon_c}
+\tfrac{1-\gamma}{\gamma}\,\delta_c\Bigr),
\qquad
\delta=m\,\delta_c .
\label{eq:indep-cost}
\end{equation}
Given $B$, we set $\delta_c=\delta/m$ and solve \cref{eq:indep-cost} for $\varepsilon_c$ to obtain the per-candidate budget $B_c$.  This budget depends only on the distribution of $K$, not on the number of candidates actually evaluated, so each candidate receives a larger budget than Fixed-count search. The bound, however, requires the candidates to be sampled independently from $\pi_0$, so independent search cannot adapt its proposals based on previous outcomes.

\subsubsection*{\textbf{Adaptive randomized search.}}
The utility of pipelines varies widely across the search space, so adapting proposals to previous outcomes can concentrate the search on promising pipelines. However, Independent randomized search accounts only for the released candidate \citep{liu2019private,papernot2022hyperparameter,koskela2024privacyprofilesprivateselection}, so using the observed scores directly to guide the search breaks its guarantee and can leak information about the private corpus. \citet{wang2023dphypoadaptiveprivatehyperparameter} shows that the DP guarantee holds if each proposal stays within fixed factors of $\pi_0$.  Adaptive search therefore replaces the fixed $\pi_0$ of independent randomized search with a proposal that changes with the history of evaluated candidates and their scores, bringing together the benefits of independent trials and adaptive proposals. Following Fixed-count search, we instantiate the proposal with Bayesian optimization using Thompson sampling to define a distribution over pipelines. Following
\citet{wang2023dphypoadaptiveprivatehyperparameter}, we clip this distribution
so that the proposal $\pi_j(\cdot\mid h_j)$ for the $j$-th candidate satisfies
\begin{equation}
c\,\pi_0(r)\le\pi_j(r\mid h_j)\le C\,\pi_0(r)
\quad\forall r\in\mathcal R,
\quad 0<c\le1\le C<\infty .
\label{eq:proposal-bounds}
\end{equation}
The lower bound ensures that no pipeline is excluded, and the upper bound limits how strongly the search concentrates on promising pipelines, thereby trading off privacy and utility. Setting $c=C=1$ recovers independent search.

Adaptive search thus draws the number of candidates $K$ from \cref{eq:tnb}. For each candidate, it samples a pipeline from the proposal $\pi_j$, executes it under the per-candidate budget $B_c$, and adds the pipeline and its score to the history. After $K$ candidates, it releases the highest-scoring one.  \citet{wang2023dphypoadaptiveprivatehyperparameter} bound the cost for pure-DP candidates, and we extend their analysis to our approximate-DP candidates (\cref{prop:search}) to obtain the per-candidate budget (\cref{app:adaptive-proof}).

\begin{proposition}[Adaptive randomized search guarantee, extending
\protect\citet{wang2023dphypoadaptiveprivatehyperparameter}]
\label[proposition]{prop:search}
Suppose every candidate run is $(\varepsilon_c,\delta_c)$-DP with respect to the private corpus, the number of candidates follows \cref{eq:tnb}, and the proposals satisfy \cref{eq:proposal-bounds}. Then the search is $(\varepsilon,\delta)$-DP with
\begin{equation}
\varepsilon
=\varepsilon_c
+(\eta+1)\log\Bigl(e^{\varepsilon_c}+\tfrac{1-\gamma}{\gamma}\,\delta_c\Bigr)
+(\eta+2)\log\frac{C}{c},
\qquad
\delta=mC\,\delta_c .
\label{eq:search-bound}
\end{equation}
\end{proposition}

The three terms being summed above for $\varepsilon$ are the cost of a single candidate, the cost of selecting among a random number of candidates, and the cost of adaptation.

\begin{algorithm}[t]
\caption{Independent or Adaptive Randomized search.}
\label{alg:search}
\begin{algorithmic}[1]
\REQUIRE private corpus $D$, private validation summary $\widetilde V$,
  budget $B$, proposal distribution $\pi_0$, parameters $\eta,\gamma$,
  mode $\in\{\textsc{independent},\textsc{adaptive}\}$
\IF{mode $=$ \textsc{independent}}
  \STATE Set the per-candidate budget $B_c$ from $B$
    \COMMENT{\cref{eq:indep-cost}}
\ELSE
  \STATE Set the per-candidate budget $B_c$ from $B$
    \COMMENT{\cref{eq:search-bound}}
\ENDIF
\STATE Draw the number of candidates $K\sim\operatorname{TNB}(\eta,\gamma)$
  \COMMENT{\cref{eq:tnb}}
\STATE $h_1\gets\varnothing$ \COMMENT{history of candidates and scores}
\STATE $\pi_1\gets\pi_0$ \COMMENT{data-independent proposal}
\FOR{$j=1,\ldots,K$}
  \STATE Sample a pipeline $r_j\sim\pi_j$
  \STATE Generate a synthetic corpus $S_j\gets\mathcal M_{r_j,B_c}(D)$ 
  \STATE Score it against  $\widetilde V$: $z_j\gets U(S_j;\widetilde V)$  \COMMENT{\cref{sec:private-utility}}
  \STATE Record $h_{j+1}\gets h_j\cup\{(r_j,z_j)\}$
  \IF{mode $=$ \textsc{independent}}
    \STATE $\pi_{j+1}\gets\pi_0$ \COMMENT{proposal stays fixed}
  \ELSE
  \STATE Update the proposal $\pi_{j+1}(\cdot\mid h_{j+1})$
    \COMMENT{bounded by \cref{eq:proposal-bounds}}
\ENDIF
\ENDFOR
\STATE $j^\star\gets\arg\max_j z_j$
\RETURN $(r_{j^\star},S_{j^\star})$
\end{algorithmic}
\end{algorithm}

\subsection{Privacy Accounting}
\label{sec:pipeline-accounting}
The privacy accountant guarantees that every pipeline $r=(G,\theta,\rho)$ is $(\varepsilon,\delta)$-DP for its budget $B=(\varepsilon,\delta)$. It calibrates the noise of each operation $t \in G$, according to its hyperparameters $\Theta_t$ and its share $\rho_t\varepsilon$ of the budget, such that the composed privacy guarantee of the pipeline satisfies $B$. A standalone pipeline receives the practitioner's budget $B$, and each candidate in the search receives the per-candidate budget $B_c$ (\cref{sec:pipeline-search}).
Every private operation privatizes its output with the Gaussian mechanism (\cref{sec:privacy_of_GDP}), so the accountant composes them in GDP, which bounds the total privacy loss more tightly than splitting $\varepsilon$ and
$\delta$ among each operation of the pipeline and summing \citep{dong2019gaussiandifferentialprivacy,liu2022identification}. It converts
the budget into a total GDP parameter $\mu_B$ and divides it among the private operations according to $\rho$, so that
$\sum_t \mu_t^2 = \mu_B^2$
\refstepcounter{equation}\label{eq:composition}~(\theequation).
For accounting details, refer to Appendix \ref{app:accounting}.

\begin{proposition}[Pipeline guarantee]
\label[proposition]{prop:pipeline}
For any pipeline $r\in\mathcal R$ and budget $B=(\varepsilon,\delta)$, the
calibrated pipeline $\mathcal M_{r,B}$ is $(\varepsilon,\delta)$-DP.
\end{proposition}
 
\begin{table*}[t]
\centering
\caption{\textbf{Synthesis results at $\varepsilon=4$.} \system\ attains the best objective on every dataset. We report the objective and salient evaluation metrics for each dataset. The budget of \system\ covers both the search and the released corpus, and each baseline uses the full budget. PubMed uses $U=\mathrm{MS}-0.2\,\mathrm{FID}$ and QMSum uses
$U=\mathrm{MS}-0.2\,\mathrm{FID}+0.5\,\mathrm{TS}$, where MS is the mean
similarity, FID the Fr\'echet Inception Distance, and TS the transcript score. WildChat uses the topic divergence JS, where lower is better.}
\label{tab:main-results}
\small
\setlength{\tabcolsep}{3pt}
\renewcommand{\arraystretch}{1.1}
\sisetup{detect-weight=true,detect-family=true,group-digits=false}
\begin{tabular*}{\textwidth}{@{\extracolsep{\fill}}l*{8}{S[table-format=1.4]}@{}}
\toprule
& \multicolumn{1}{c}{\textbf{WildChat}}
& \multicolumn{4}{c}{\textbf{QMSum}}
& \multicolumn{3}{c}{\textbf{PubMed}} \\
\cmidrule(lr){2-2}\cmidrule(lr){3-6}\cmidrule(lr){7-9}
\textbf{Method}
& {$U=\mathrm{JS}\downarrow$}
& {$U\uparrow$} & {MS$\uparrow$} & {FID$\downarrow$} & {TS$\uparrow$}
& {$U\uparrow$} & {MS$\uparrow$} & {FID$\downarrow$} \\
\midrule
GPT-5.4-mini
& 0.3970 & 0.3605 & 0.3002 & 0.9942 & 0.5182 & 0.1224 & 0.2479 & 0.6274 \\
DP Keyword
& 0.2795 & 0.5100 & \bfseries 0.4121 & 0.8109 & 0.5200 & 0.1553 & 0.2565 & 0.5061 \\
DP $n$-gram
& \underline{0.1915} & 0.4854 & 0.3822 & 0.8184 & 0.5337 & 0.1845 & 0.2521 & 0.3380 \\
DP-KPS
& 0.2361 & 0.4635 & 0.3383 & \underline{0.7993} & 0.5702 & 0.1901 & 0.2605 & 0.3519 \\
Aug-PE
& 0.2791 & \underline{0.5149} & 0.3727 & 0.8291 & \bfseries 0.6160 & 0.1871 & 0.2492 & \bfseries 0.3109 \\
MAPLE
& 0.2369 & 0.3952 & 0.2922 & 0.9585 & 0.5893 & 0.1917 & 0.2560 & 0.3214 \\
\midrule
\system
& \bfseries 0.1540 & \bfseries 0.5545 & \underline{0.4075} & \bfseries 0.7774 & \underline{0.6049} & \bfseries 0.2113 & \bfseries 0.2738 & \underline{0.3127} \\
\bottomrule
\end{tabular*}
\end{table*}
\subsection{Private Utility Evaluation}
\label{sec:private-utility}

Practitioners often require synthetic corpora to preserve
different properties of the private data depending on the application. \system\ therefore lets the practitioners choose the objective $U$ according
to their needs. To demonstrate this flexibility in experiments, we choose corpus specific objectives, targeting their relevant properties. 
To guide the search, \system\ evaluates $U$ by comparing each synthetic
corpus with a held-out private validation corpus $V$. These
comparisons determine the selected pipeline. Since the validation documents are private, \system\ evaluates the candidate pipelines under DP with respect to $V$ rather than the test set
\citep{liu2019private,papernot2022hyperparameter,gong2025dpimagebench}. We account for access to private validation corpus statistics $\widetilde V$ under the budget $B$ \citep{10.1145/1559845.1559850,gong2025dpimagebench}.

\subsubsection*{\textbf{Embedding objective.}}
The embedding objective measures how closely the synthetic corpus reproduces the content of the private documents. We use an average cosine similarity (MS) between synthetic and validation documents and the distributional distance captured in Fr\'echet Inception distance (FID), both frequently used in prior work \cite{xie2024differentially, heusel2017gans}. $V$ is summarized by the mean $m_V$ of its embeddings and their covariance $C_V$, with $m_S$ and $C_S$ computed similarly from $S$. We trade-off these embedding based measures as:
\begin{equation}
U=\mathrm{MS}(m_S,m_V)-0.2\,\mathrm{FID}(m_S,C_S,m_V,C_V).
\label{eq:utility}
\end{equation}
Since evaluating $U$ requires privatizing $m_V$ and $C_V$, we release these with Gaussian noise following \citet{hou2023privately}, 
We detail this in \cref{app:private-utility}. In experiments (\S\ref{sec:experiments}), use this objective for the PubMed dataset \citep{yu2023trainingpubmed} where we aim to preserve biomedical abstracts topical distributions.

\subsubsection*{\textbf{Transcript score.}}
In meeting transcripts (QMSum; \citep{zhong-etal-2021-qmsum}), the
synthetic corpus aims to capture how the transcript is organized, such as
the number of speakers and the length of turns, so we add a transcript score (TS) that measures how closely
the organization of synthetic transcripts matches that of the private meetings: $U=\mathrm{MS}-0.2\,\mathrm{FID}+0.5\,\mathrm{TS}$. 

Each transcript is a sequence of speaker turns, from which we compute seven structural features, such as the number of speakers and the mean length of turns, and discretize each into fixed public bins, so that a corpus $S$ yields one normalized histogram $h_f(S)$ per feature $f$.
TS measures how closely these histograms match the privately released histograms of $V$, denoted $h_f(\widetilde V)$, with the Jensen--Shannon divergence normalized to $[0,1]$:
\begin{equation}
\mathrm{TS}=1-\frac{1}{7}\sum_{f=1}^{7}
\mathrm{JS}\bigl(h_f(S),h_f(\widetilde V)\bigr),
\label{eq:ts}
\end{equation}

\subsubsection*{\textbf{Topic distribution.}}
WildChat conversations span a wide range of user requests, and a synthetic corpus can be used to reflect this range in similar proportions.  Deriving topics from $V$ would leak private information through the topics,
so we define them by $50$ random directions in embedding space and assign each conversation to the direction onto which its embedding projects most strongly. This ensures that the topical diversity of the private corpus is optimized for.
The search minimizes the Jensen--Shannon divergence
$\mathrm{JS}\bigl(p(S),p(\widetilde V)\bigr)$ between the topic distribution $p(\cdot)$ of $S$ and the privatized topic distribution of $V$ (\cref{app:private-utility}).

\subsubsection*{\textbf{Scoring candidates.}}
For every objective, the search scores the synthetic corpus of candidate $j$
against the released statistics,
\begin{equation}
z_j=U\bigl(S_j;\widetilde V\bigr).
\label{eq:private-score}
\end{equation}
Note that, since $z_j$ depends on $V$ only through $\widetilde V$, scoring any number of
candidates is post-processing, and the search is $(\varepsilon,\delta)$-DP with
respect to $V$ \citep{dwork2014foundation}. Across objectives and privacy levels, we find that the the private scores closely preserve the ranking of candidates under the exact scores (\cref{tab:score-fidelity}).

\section{Experimental Settings}
\label{sec:experiments}

\subsubsection*{\textbf{Datasets and setup.}}
We evaluate \system\ on three public datasets from different
domains with diverse document structures. QMSum \citep{zhong-etal-2021-qmsum} contains long transcripts of meetings
between multiple speakers across diverse domains (legal, enterprise, academic etc.). WildChat
\citep{zhao2024wildchat} contains real user--assistant conversations on a wide
range of topics and requests. PubMed \citep{yu2023trainingpubmed} contains biomedical abstracts, which are
short scientific texts with specialized terminology representative of private corpora like electronic health records. Further details on the datasets are given in \cref{tab:datasets}.

{{\textbf{Baselines.}}
We compare against five DP synthesis methods and a public synthesis method using an LLM (GPT-5.4-mini) that generates synthetic text without accessing the private corpus. For public synthesis we perform generation in two steps, prompting GPT-5.4-mini to generate a prompt with metadata given the private dataset description, followed by generation. DP keywords \citep{Gopi2020DifferentiallyPS} releases keywords that recur across the private corpus to seed generation prompts. DP $n$-grams \citep{Kim2021DifferentiallyPN} releases frequent multi-word phrases to seed the prompts. DP-KPS \citep{Nagesh2025PrivateTG} samples keyphrases
from a DP estimate of their density in embedding space and seeds each prompt with them. These 3 methods are composed with generation using a LLM.
Aug-PE \citep{xie2024differentially} iteratively refines synthetic text toward the private corpus using privatized feedback. MAPLE \citep{chien2026maplemetadataaugmentedprivate} releases DP metadata of the private corpus to initialize Aug-PE.

{{\textbf{Evaluation setup.}}
We evaluate privacy budgets $B=(\varepsilon,\delta)$ with $\varepsilon\in\{2,4,8\}$
and $\delta=1/(N\log N)$, where $N=|D|$, so that $\delta$ shrinks with the size of
each private corpus, ensuring a strong privacy guarantee \citep{yue-etal-2023-synthetic, gong2025dpimagebench,xie2024differentially}.  Each baseline is executed on private test set $D$ with the full budget $B$. For \system, $B$ covers the complete search on $D$. All methods on a specific dataset use the same generation model; i.e. GPT-5.4-mini for PubMed
and GPT-5.4-nano for QMSum and WildChat. Therefore, we diversify generation models across datasets to demonstrate the generalization of \system, yet keep API cost in check without running all models on all datasets. We use
\texttt{text-embedding-3-large} for embeddings text.
The search in \system\ is guided by the utility objective $U$ -- we use dataset specific objectives given the different definitions of utility (\cref{sec:private-utility}). During the search, $U$ is calculated w.r.t the private validation summary $\widetilde V$, and we report the final metrics on the private corpus $D$.

\begin{table*}[t]
\centering
\caption{\textbf{Search procedures at $\varepsilon=4$.} Adaptive search
attains the best objective on every dataset. All procedures use the same total budget, and fixed-count search evaluates $K=30$ candidates.}
\label{tab:search-all-eps4}
\small
\setlength{\tabcolsep}{3.5pt}
\renewcommand{\arraystretch}{1.15}
\sisetup{detect-weight=true,detect-family=true,group-digits=false}
\begin{tabular*}{\textwidth}{@{\extracolsep{\fill}}l c *{8}{S[table-format=1.4]}@{}}
\toprule
& & \multicolumn{1}{c}{\textbf{WildChat}}
  & \multicolumn{4}{c}{\textbf{QMSum}}
  & \multicolumn{3}{c}{\textbf{PubMed}}\\
\cmidrule(lr){3-3}\cmidrule(lr){4-7}\cmidrule(lr){8-10}
\textbf{Search procedure} & \textbf{Planner}
& {$U\downarrow$}
& {$U\uparrow$} & {MS$\uparrow$} & {FID$\downarrow$} & {TS$\uparrow$}
& {$U\uparrow$} & {MS$\uparrow$} & {FID$\downarrow$}\\
\midrule
Fixed ($K=30$) & BO & 0.2014 & 0.5362 & 0.3853 & 0.7690 & 0.6095 & 0.2055 & \bfseries 0.2747 & 0.3459 \\
Fixed ($K=30$) & LLM & 0.2145 & 0.5344 & 0.3675 & 0.7201 & \bfseries 0.6218 & 0.2035 & 0.2603 & 0.2840 \\
Independent & -- & 0.1725 & 0.5223 & 0.3576 & \bfseries 0.7174 & 0.6164 & 0.2093 & 0.2613 & \bfseries 0.2602 \\
\midrule
Adaptive & BO & \bfseries 0.1540 & \bfseries 0.5545 & \bfseries 0.4075 & 0.7774 & 0.6049 & \bfseries 0.2113 & 0.2738 & 0.3127 \\
\bottomrule
\end{tabular*}
\end{table*}
\subsection{Evaluating \system}

\label{sec:utility-results}

\subsubsection*{\textbf{The strongest baseline varies across settings.}}
We first examine how the baseline methods perform across datasets at $\varepsilon=4$
 (\cref{tab:main-results}). All DP methods outperform the GPT-5.4-mini public baseline, which serves as a lower bound. The strongest baseline, however,
differs across datasets, with MAPLE on PubMed, Aug-PE on QMSum, and DP $n$-grams on WildChat. On QMSum, DP keywords achieves the highest mean similarity, whereas Aug-PE achieves the highest transcript score. This variation highlights that each method captures a different aspect of the private data. Combining methods could capture several of these aspects, but
MAPLE, which combines metadata extraction with evolution in a fixed composition,
does not consistently outperform the standalone methods. Composing methods
therefore does not necessarily improve performance, and both the methods and their composition must be selected for each corpus and objective.

\subsubsection*{\textbf{\system\ achieves the highest utility on every dataset.}}
The baseline methods apply a fixed procedure on every dataset, whereas \system\
selects a pipeline for each corpus and objective. At $\varepsilon=4$, the
selected pipeline improves on the strongest baseline by $10.2\%$ on PubMed and
$7.7\%$ on QMSum, and reduces the topic divergence on WildChat by $19.6\%$
(\cref{tab:main-results}). On evaluation metrics \system also achieves top 1 (bold) or 2 (underlined) performance. The strongest baseline differs across these
datasets, so choosing a single method in advance requires knowing which one
suits the corpus. \system\ finds this suitable pipeline by optimizing the utility of the candidates on the private corpus. Searching over compositions thus lets \system\ compose the methods that suit each corpus and improves the performance, even though each candidate runs with a per-candidate budget $B_c$ smaller than the budget $B$ given to each
baseline. We examine the pipelines found by \system\ in \S\ref{sec-ablation}.

\subsubsection*{\textbf{Comparison of search procedures.}}
We compare the search procedures of \cref{sec:pipeline-search} at $\varepsilon=4$ (\cref{tab:search-all-eps4}). The procedures differ in how candidates are proposed and how their privacy cost is accounted for. We run fixed-count search with $K=30$ candidates, dividing the budget equally among them, and propose candidates with either Bayesian optimization or an LLM. We observe that the explicit modeling pipeline utilities of Bayesian optimization guides the search better than the LLM, outperforming it on every dataset. We further observe that independent search, which gives each candidate a larger budget, improves on fixed-count search on PubMed and WildChat, but its gains vary across datasets, as its proposals are drawn from a fixed distribution rather than guided toward higher utility.  Finally, we see that adaptive search, which retains the larger per-candidate budget than fixed-search and adapts its proposals based on previous outcomes, attains the highest utility on every dataset, improving on the next-best search by $1.0\%$ on PubMed and $3.4\%$ on QMSum, and on WildChat by $10.7\%$.

\subsection{Analyzing \system}
\label{sec-ablation}

\subsubsection*{\textbf{Selected pipelines across budgets.}}
\Cref{tab:selected-pipelines} reports the pipeline selected by \system\ at each budget and how the budget is divided between its operations. Within each dataset, the source remains the same across budgets, indicating that the choice of source depends mainly on the corpus. On QMSum, the share allocated to DP keywords grows from $0.5$ at $\varepsilon=2$ to $0.9$ at $\varepsilon=8$. As the budget grows,  \system\ shifts the additional budget toward the source. Correspondingly, the utility increases from $0.5231$ to $0.5622$, likely because QMSum is small ($725$ transcripts versus $10{,}000$ documents elsewhere) and its keyword counts are low relative to the noise, so the additional budget lets DP keywords retain more information. On PubMed and WildChat, \system\ likewise adapts the composition and the allocation as the budget grows. The selected pipeline thus changes with the budget as well as with the corpus. 

\subsubsection*{\textbf{Baselines vs \system\ across privacy budgets.}}
\Cref{tab:pubmed-objective-budgets,tab:qmsum-objective-budgets,tab:wildchat-objective-budgets} report the objective across privacy budgets $\varepsilon\in\{2,4,8\}$.
\system\ attains the highest utility at every budget, and its gain over the
strongest baseline grows with $\varepsilon$ on every dataset, from $8.9\%$ to
$12.7\%$ on PubMed, from $6.5\%$ to $8.1\%$ on QMSum, and from $2.8\%$ to
$19.9\%$ on WildChat. However, the baselines do not always benefit from a larger budget.
Some improve as $\varepsilon$ grows, such as DP keywords on PubMed from
$\varepsilon=4$ to $\varepsilon=8$, whereas others stagnate or decline, such as DP-KPS on PubMed and DP $n$-grams on QMSum. This suggests that the utility of a single method saturates and additional budget no longer improves performance.  Spending this budget on composing methods instead continues to improve utility, as shown in the growing gains from \system.

\begin{table}[!t]
\centering
\caption{\textbf{Pipelines selected by \system} and their budget
across operations, which vary with the dataset and budget.}
\label{tab:selected-pipelines}
\footnotesize
\setlength{\tabcolsep}{2pt}
\renewcommand{\arraystretch}{1.08}
\sisetup{detect-weight=true,detect-family=true,group-digits=false}
\begin{tabular*}{\columnwidth}{@{\extracolsep{\fill}}lcllc@{}}
\toprule
\textbf{Dataset} & $\varepsilon$ & \textbf{Source} & \textbf{Generator} & $\rho$ \\
\midrule
WildChat & $2$ & $\text{DP-KPS}_{\mathrm{ind}}$ & $\text{Paraphrase}_{\mathrm{prob}}$ & $(0.5,\,0.5)$ \\
 & $4$ & $\text{DP-KPS}_{\mathrm{ind}}$ & $\text{Masked}_{\mathrm{rank}}$ & $(0.3,\,0.7)$ \\
 & $8$ & $\text{DP-KPS}_{\mathrm{ind}}$ & $\text{Masked}_{\mathrm{rank}}$ & $(0.3,\,0.7)$ \\
\addlinespace[3pt]
QMSum & $2$ & DP Keyword & $\text{Paraphrase}_{\mathrm{rank}}$ & $(0.5,\,0.5)$ \\
 & $4$ & DP Keyword & $\text{Paraphrase}_{\mathrm{rank}}$ & $(0.7,\,0.3)$ \\
 & $8$ & DP Keyword & $\text{Paraphrase}_{\mathrm{prob}}$ & $(0.9,\,0.1)$ \\
\addlinespace[3pt]
PubMed & $2$ & $\text{DP-KPS}_{\mathrm{ind}}$ & $\text{Masked}_{\mathrm{prob}}$ & $(0.7,\,0.3)$ \\
 & $4$ & $\text{DP-KPS}_{\mathrm{ind}}$ & $\text{Masked}_{\mathrm{prob}}$ & $(0.1,\,0.9)$ \\
 & $8$ & $\text{DP-KPS}_{\mathrm{ind}}$ & $\text{Masked}_{\mathrm{rank}}$ & $(0.3,\,0.7)$ \\
\bottomrule
\end{tabular*}
\end{table}

\subsubsection*{\textbf{Search procedures across budgets.}}
We observe that the ranking of the search procedures at $\varepsilon=4$ largely persists at other budgets (\cref{tab:search-objectives-all}), but the advantage of adaptive over fixed-count search
is largest when the budget is small. At $\varepsilon=2$, fixed-count search with Bayesian optimization trails adaptive search by $6.7\%$ on PubMed and $6.5\%$ on QMSum, and adaptive search reduces its topic divergence on WildChat by $20.9\%$. At $\varepsilon=8$, the gap narrows to $0.3\%$ on PubMed and $2.1\%$ on QMSum. Fixed-count search evaluates $K=30$ candidates, whereas adaptive search
evaluates $60$ in expectation, with a slightly larger budget. The gap therefore stems from fixed-count search exploring fewer candidates. This suggests that at small budgets utility is more sensitive to the choice of composition, hyperparameters, and budget allocation, so a broader search performs better, whereas at larger budgets fewer candidates suffice.

\section{Conclusion}
\label{sec:conclusion}

DP synthetic text allows private corpora to be shared and used under a formal guarantee, but no single synthesis method suits every dataset. Combining complementary methods and choosing the composition for each dataset can improve utility, yet existing methods are analyzed in isolation, and choosing among them on private data itself consumes privacy. In response, we introduced \system, a framework that brings existing DP text-synthesis methods together, automatically calibrates any composition of them to the practitioner's privacy budget, and selects a pipeline for each dataset while keeping the entire search within the privacy budget. Our results show that composed pipelines outperform every standalone method across three corpora, but the effective composition differ across the datasets. Thus, \system\ moves DP text synthesis from selecting a single method with bespoke tuning and toward optimizing pipelines toward datasets and application specific objectives.

\bibliographystyle{ACM-Reference-Format}
\bibliography{iclr2027_conference}

\appendix

\section{Operation Library Details}
\label{app:tool_library_details}

In this section, we detail the operations in \system\ (\cref{tab:roles}), most of
which implement methods from prior work. For each operation, we specify its
private releases, their sensitivity, and how they are used to generate the synthetic corpus, together with any changes made to integrate the operation with
the accountant. No operation requires model training.

\textbf{Privacy of operations.}
\label{app:op-privacy}
In \system, every private operation is implemented with the GDP (\cref{sec:privacy_of_GDP}), so that any combination of operations can be tightly composed by the accountant (\cref{app:accounting}). Each private operation $t \in \mathcal{L}$ adds Gaussian noise to the vectors it computes from the corpus: a vector $f(D)$ with $\ell_2$-sensitivity $\Delta$ is perturbed as
\[
\begin{aligned}
&f(D)+Z,\qquad Z\sim\mathcal N(0,\sigma^2I),\qquad \sigma=\Delta/\mu_t ,
\label{eq:add_g_noise}
\end{aligned}
\]
where $\mu_t$ is the GDP parameter that the accountant assigns to the operation based on the pipeline.
Sensitivities are bounded by per-document contribution caps, denoted $k$ throughout. 
Noise, however, does not hide an item's occurrence in the corpus so operations that output items found in the corpus, such as keywords, keep only items whose noisy count exceeds a threshold $\tau_t$ (\cref{eq:threshold}), which bounds the probability
of revealing an item from a single document by a reserved share $\delta^{\mathrm{sup}}_t$ of $\delta$. 
\subsection{Sources}
A source supplies the initial content that guides generation and outputs a set of prompts for synthetic document generation.
\subsubsection*{\textbf{Public keywords.}}
\label{app:op-public-keywords}
This source operator prompts an LLM to propose keywords for a given domain and forms
generation prompts from the sampled keywords. It does not access the private
corpus and incurs no privacy cost.
\subsubsection*{\textbf{DP keywords.}}
\label{app:op-keywords}
Following DP set union \citep{Gopi2020DifferentiallyPS}, this operation outputs
keywords that recur across documents, using a thresholded Gaussian histogram
\citep{google2020delta}. An LLM extracts keywords from each document $d$, and we
keep at most $k$ distinct keywords per document, denoted $W_k(d)$. The support of the histogram is the set of keywords extracted from the corpus, and the count of each keyword $w$ is the number of documents that contain it,
\[
h(w)=\sum_{d\in D}\mathbf 1\{w\in W_k(d)\}
\]
Adding or removing a document changes at most $k$ of these counts by one, so
$\Delta=\sqrt k$. The operation perturbs $h$ as described in
\cref{eq:add_g_noise}, with $f=h$, adding Gaussian noise to obtain $\widetilde h(w)$.
Keywords whose noisy count reaches the threshold $\tau_t$  (\cref{eq:threshold})
form the output set $\mathcal W=\{w:\widetilde h(w)\ge\tau_t\}$. Prompts sample
keywords from $\mathcal W$ with probabilities proportional to $\widetilde h(w)$.

\subsubsection*{\textbf{DP keyword clusters.}}
\label{app:op-keyword-clusters}
DP keywords releases each keyword independently, so a prompt may combine keywords that never co-occur in the corpus. Adapting \citet{Mori2025DifferentiallyPS}, this operation groups keywords around anchor keywords, so that the keywords in a prompt come from documents that share an anchor. It makes two releases, with parameters $\mu_t^{(1)}$ and $\mu_t^{(2)}$.

First, it releases the keyword histogram $h$ of \cref{app:op-keywords} with $\mu_t^{(1)}$ and takes as anchors $\Lambda$ the keywords with the largest noisy counts among those that pass the threshold. Each document $d$ is then assigned to at most $g$ anchors that it contains, $\Lambda(d)\subseteq\Lambda\cap W_k(d)$.

Second, it releases with $\mu_t^{(2)}$ a co-occurrence histogram that counts, for each anchor $a\in\Lambda$ and keyword $w$, the documents assigned to $a$ that contain $w$,
\[
H(a,w)=\sum_{d\in D}\mathbf 1\{a\in\Lambda(d),\,w\in W_k(d)\}.
\]
A document adds one to at most $gk$ counts, so $\Delta=\sqrt{gk}$. Keywords whose noisy count passes the threshold form the set $\mathcal W_a$ for each anchor. A prompt is formed by sampling an anchor $a$ and then keywords from $\mathcal W_a$ in proportion to their noisy counts.
\subsubsection*{\textbf{DP $n$-grams.}}
\label{app:op-ngrams}
Following \citet{Kim2021DifferentiallyPN}, this operation captures which tasks recur across the corpus. An LLM first rewrites each document into a generalized task description, which remains
private. The operation then obtains phrases from the documents, from single words up to a maximum length $n$.
At each length $j$, it builds a histogram $h_j$ over candidate phrases. At $j=1$, the candidates are the words in the descriptions; at $j\ge2$, they are the
phrases whose two sub-phrases of length $j-1$ passed the threshold at the previous length. Each document contributing at most $k$ candidates. It then perturbs $h_j$ as in \cref{app:op-privacy}, dividing $\mu_t$ equally among the $n$ histograms. At length one, the candidates are words taken directly from the documents, so revealing one could disclose a word that occurs in a single document. We protect these words with the threshold obtained from \cref{eq:threshold}. At lengths $j\ge2$, the candidates are formed from phrases that already passed the threshold, so revealing them does not require support thresholding. Prompts are built from the phrases released at all lengths.

\subsubsection*{\textbf{DP-KPS Independent.}}
DP Keyphrase Prompt Seeding \citep{Nagesh2025PrivateTG} chooses the keyphrases to seed each prompt such that they reflect the private corpus. It models the corpus as a kernel density over keyphrase embeddings, estimated under DP \citep{pmlr-v202-wagner23a}, and samples prompt keyphrases from this density. The operation utilizes a public vocabulary $\mathcal U$ for the method. From each document, it takes at most $k$ keyphrases that appear in $\mathcal U$ and releases their document-frequency histogram ($\Delta=\sqrt k$), keeping the $S$ most frequent as the vocabulary $\widetilde{\mathcal U}$ .  It then embeds the keyphrases in $\widetilde{\mathcal U}$ and maps each embedding to a feature vector with a random feature map $\psi$ of $n_f$ features. Each document is then represented by the average feature vector $g(d)$ of its keyphrases,  and the operation releases a noisy version $\widetilde G$ of the sum $G=\sum_d g(d)$, with $\Delta=\sqrt{2n_f}$, from which the density at any keyphrase can be computed. Each prompt samples $n_p$ keyphrases independently from $\widetilde{\mathcal U}$ in proportion to their estimated density,
\[
\Pr(u)\propto\max\Bigl\{\tfrac{1}{n_f}\,\psi\bigl(e(u)\bigr)^{\top}\widetilde G,\,0\Bigr\}.
\]

\subsubsection*{\textbf{DP-KPS Iterative.}}
\label{app:op-kps-iterative}
Independent sampling ignores which keyphrases occur together, so a prompt may combine keyphrases that never appear in the same document. The iterative variant \citep{Nagesh2025PrivateTG} builds each prompt iteratively, choosing each keyphrase according to how densely it occurs together with the keyphrases already chosen, estimated by the DP kernel density over keyphrase sequences. It  replaces the independent variant's single density estimate with estimates over sequences of keyphrases. Estimate $\ell$ represents a document by the concatenated embeddings of its first $2^\ell$ keyphrases, so that the longest estimate covers a full prompt of $n_p$ keyphrases,
\[
\ell=0,\ldots,q-1,
\qquad
q=\lceil\log_2 n_p\rceil+1 .
\]
Each estimate has $\Delta=\sqrt{2n_f}$, and the $q$ estimates divide the density step's share of $\mu_t$ equally. To limit the number of estimates that share the budget, densities are
estimated only for sequences of $1,2,4,\ldots$ keyphrases, and a sequence of any
other length is scored with the estimate for the next larger length. Then to choose the next keyphrase for the prompt, each candidate is appended to the keyphrases already drawn, scored, and sampled with probability proportional to its score.


\begin{table}[ht]
\centering
\footnotesize
\setlength{\tabcolsep}{3pt}
\renewcommand{\arraystretch}{0.8}

\caption{Operations in the library and the hyperparameters that \system\ searches for each. \Cref{app:tool_library_details} describes each operation and its privacy guarantee.}
\label{tab:operations}
\label{tab:operations}

\begin{tabularx}{\linewidth}{@{}
  >{\raggedright\arraybackslash}p{0.25\linewidth}
  >{\raggedright\arraybackslash}X@{}}
\toprule
\textbf{Operation} & \textbf{Searched hyperparameters} \\
\midrule

\multicolumn{2}{@{}l}{\textbf{Source operations}} \\
\addlinespace[3pt]

Public keywords
& Keywords per prompt $\in\{5,10\}$. \\

\addlinespace[4pt]
DP keywords \citep{Gopi2020DifferentiallyPS}
& Keywords per prompt $\in\{5,10\}$;
keywords per document $\in\{6,8,12\}$. \\

\addlinespace[4pt]
DP keyword clusters \citep{Mori2025DifferentiallyPS}
& Keywords per prompt $\in\{5,10\}$;
keywords per document $\in\{6,8,12\}$;
anchors $\in\{8,16,32\}$. \\

\addlinespace[4pt]
DP $n$-grams \citep{Kim2021DifferentiallyPN}
& Keywords per prompt $\in\{5,10\}$;
maximum $n$-gram order $\in\{1,2,3\}$;
$n$-grams per document $\in\{6,8,12\}$. \\

\addlinespace[4pt]
DP keyphrases (independent) \citep{Nagesh2025PrivateTG}
& Keywords per prompt $\in\{5,10\}$;
keyphrases per document $\in\{6,8,12\}$;
vocabulary share of stage budget $\in\{0.2,0.3\}$;
top $S\in\{500,1000,1500\}$ noisy vocabulary terms. \\

\addlinespace[4pt]
DP keyphrases (iterative) \citep{Nagesh2025PrivateTG}
& Keywords per prompt $\in\{5,10\}$;
keyphrases per document $\in\{6,8,12\}$;
vocabulary share of stage budget $\in\{0.2,0.3\}$;
top $S\in\{500,1000,1500\}$ noisy vocabulary terms;
keywords per prompt decides the number of KDE releases,
$\lceil\log_2 \text{Keywords per prompt}\rceil+1\in\{4,5\}$. \\

\midrule
\multicolumn{2}{@{}l}{\textbf{Enricher operations}} \\
\addlinespace[3pt]

DP structure enrichment
& Feature clipping norm $\in\{0.5,0.8,1.1\}$. \\

\midrule
\multicolumn{2}{@{}l}{\textbf{Generator operations}} \\
\addlinespace[3pt]

Direct generation & None. \\

\addlinespace[4pt]
Paraphrase PE \citep{xie2024differentially}
& Survivor selection $\in\{\mathrm{prob},\mathrm{rank}\}$;
refinement rounds $\in\{2,5,10\}$. \\

\addlinespace[4pt]
Masked PE \citep{xie2024differentially}
& Survivor selection $\in\{\mathrm{prob},\mathrm{rank}\}$;
refinement rounds $\in\{2,5,10\}$. \\

\bottomrule
\end{tabularx}
\end{table}

\subsection{Enricher}

\subsubsection*{\textbf{DP structure enrichment.}}
\label{app:op-structure}
Sources capture what documents are about but not how they are organized. This operation aims to extract that information about the private documents. A public, domain-specific schema specifies $s$ structural features, for example speaker counts and turn lengths for meeting transcripts or
sentence counts for abstracts. Each feature of a document $d$ is clipped to a fixed
public range and scaled to $[0,1]$, giving a vector $x(d)\in[0,1]^s$. The
operation privatizes the average
\[
v=\frac{1}{n_0}\sum_{d\in D}x(d)
\]
with the Gaussian mechanism (\cref{app:op-privacy}), where $n_0$ is a fixed
public normalizer. Adding or removing a document changes $v$ by at most
$\Delta=\sqrt s/n_0$. 
The noisy vector is mapped back to the original feature scales, rendered as textual instructions, and appended to each prompt.

\subsection{Generators}

\subsubsection*{\textbf{Direct generation.}}
\label{app:op-direct}
An LLM generates synthetic documents from the prompts supplied by the preceding
operations. All of its inputs are public or already privatized, so it incurs no
privacy cost.

\subsubsection*{\textbf{Paraphrase evolution.}}
\label{app:op-paraphrase}
This operations is based on the Private Evolution procedure of \citet{xie2024differentially}. It
treats synthesis as an evolutionary search: in each round, the private corpus votes on which synthetic documents resemble it most, the most-voted documents are kept as parents, and an LLM produces variations of the parents by paraphrasing to form the next population. The initial population is generated by an LLM from a public set of prompts (\cref{app:op-public-keywords}), and the procedure refines the population for $T$ rounds. In round $t$, each private document votes for the synthetic document closest to it in a embedding space, resulting in \ a vote histogram $H_t$. Since each private document casts exactly one vote, adding or removing a document changes one count by one, so $\Delta=1$. $H_t$ is then perturbed (\cref{app:op-privacy}), with the $T$ rounds dividing $\mu_t$ equally, so each round uses $\mu_t/\sqrt T$ budget. Parents are
then selected from the noisy counts, either sampled with probability proportional to their counts (probability selection) \cite{lin2024differentially} or chosen as those with the largest counts (rank selection) \cite{xie2024differentially}, and an LLM paraphrases each parent to form the next population. The population after the last round is the synthetic corpus. 

\paragraph{\textbf{Masked evolution.}}
\label{app:op-masked}
This variant follows paraphrase evolution, with the same voting, selection, and
accounting, but produces variations differently: instead of paraphrasing a
parent, it masks each of the parent's tokens independently with probability
$\zeta$ and has an LLM fill in the masked positions \cite{xie2024differentially}. Small $\zeta$ yields local
edits that preserve most of the parent, while large $\zeta$ keeps only a
scaffold and lets the LLM rewrite the rest of the document.

\begin{table}[t]
\centering
\small
\caption{\textbf{Datasets.} $|D|$ is the size of the private corpus, $|V|$ the
size of the private validation corpus, and $|S|$ the number of generated
synthetic documents.}
\label{tab:datasets}
\begin{tabular}{llrrr}
\toprule
Dataset & Domain & $|D|$ & $|V|$ & $|S|$ \\
\midrule
QMSum    & Meeting transcripts      & 725      & 149     & 700     \\
WildChat & User--assistant chats    & 10{,}000 & 2{,}000 & 2{,}000 \\
PubMed   & Biomedical abstracts     & 10{,}000 & 2{,}000 & 2{,}000 \\
\bottomrule
\end{tabular}
\end{table}

\section{Privacy Accounting }
\label{app:accounting}
In this section, we elaborate on how the accountant of \cref{sec:pipeline-accounting} calibrates a pipeline $r=(G,\theta,\rho)$ to its
budget $B=(\varepsilon,\delta)$. 
Every private operation privatizes its output with the Gaussian mechanism   (\cref{sec:privacy_of_GDP}), and the accountant calibrates its noise in the following steps so that the composed guarantee of the pipeline equals $B$.

\textit{Splitting $\delta$.}
Operations that release items drawn from the corpus, such as DP keywords, need to suppress items with low noisy counts so that an item contributed by a single document is unlikely to be released, and this probability is accounted for in $\delta$ (\cref{sec:protect_support}). Let $n_{\mathrm{sup}}$ be the number of such releases in the pipeline. If $n_{\mathrm{sup}}>0$, half of $\delta$ is reserved for thresholding and divided equally among these releases, and the remainder $\delta_{\mathrm G}$ is used for the Gaussian noise,
$\delta^{\mathrm{sup}}_t=\delta/(2n_{\mathrm{sup}})$ and
$\delta_{\mathrm G}=\delta/2$
\refstepcounter{equation}\label{eq:delta-split}~(\theequation).
Otherwise, $\delta_{\mathrm G}=\delta$.

\textit{Budget Allocation.}
The accountant converts the pipeline's budget $B=(\varepsilon,\delta)$ into GDP parameters $\mu_t$ for its private operations. Since all private operations are Gaussian mechanisms, the accountant composes them in GDP, which bounds the total privacy loss more tightly than splitting $\varepsilon$ and $\delta$ among them and summing \citep{dong2019gaussiandifferentialprivacy,liu2022identification}.
The accountant first converts the budget into a total GDP parameter. Writing
$h_{\delta}(\varepsilon)$ for the largest $\mu$ with
$\delta(\varepsilon;\mu)\le\delta$ (\cref{eq:gdp-conversion}), the pipeline
receives $\mu_B=h_{\delta_{\mathrm G}}(\varepsilon)$
\refstepcounter{equation}\label{eq:app-total-mu}~(\theequation).
To implement the allocation $\rho$, each private operation $t$ with share
$\rho_t>0$ receives a provisional parameter
$\bar\mu_t=h_{\delta_{\mathrm G}}(\rho_t\varepsilon)$
\refstepcounter{equation}\label{eq:app-provisional}~(\theequation).
These provisional parameters compose to $\sqrt{\sum_t\bar\mu_t^2}\le\mu_B$
and leave part of the budget unused. The accountant therefore rescales them
while preserving their proportions,
\begin{equation}
\mu_t=\mu_B\,\frac{\bar\mu_t}{\sqrt{\sum_s\bar\mu_s^2}},
\label{eq:app-allocation}
\end{equation}
which uses the full budget and satisfies \cref{eq:composition}.

\textit{Noise calibration.}
Each private operation $t$ applies a function $f_t$ to extract information from the corpus, such as keyword counts, and privatizes $f_t(D)$ with the
Gaussian mechanism. For the privatized output to satisfy $\mu_t$-GDP, its noise must have standard deviation
$\sigma_t=\Delta_2(f_t)/\mu_t$
\refstepcounter{equation}\label{eq:noise-calibration}~(\theequation).
The sensitivity $\Delta_2(f_t)$ is determined by the hyperparameters
$\theta_t$. For a keyword histogram in which each document contributes one
count to each of at most $k$ distinct keywords, $\Delta_2(f_t)=\sqrt{k}$. The
accountant sets $\sigma_t$ from $\mu_t$, given by the allocation, and
$\Delta_2(f_t)$, given by $\theta_t$, so that each operation satisfies its
assigned $\mu_t$ and, by \cref{eq:composition}, the pipeline satisfies its
budget. Operations with several releases divide $\mu_t$ among them (\cref{app:tool_library_details}).


\textit{Protecting released items.}
\label{sec:protect_support}
Some operations, such as DP keywords and DP $n$-grams, release the items they
observe in addition to their DP noised counts. For these operations noise conceals how often an item occurs, but
not whether it occurs: a keyword unique to one document can be reported, revealing the document's presence in the corpus.  These operations
therefore release an item only when its noisy count reaches a threshold, chosen
so that any item contributed by a single document is released with probability
at most the operation's share $\delta^{\mathrm{sup}}_t$ of $\delta$
\citep{google2020delta,wilson2019differentiallyprivatesqlbounded}. 

\begin{lemma}[Support threshold]
\label[lemma]{lem:app-support-suppression}
Suppose each document contributes at most one count to each of at most $c_t$
distinct items, and each observed count receives independent Gaussian noise with
standard deviation $\sigma_t$. If an item is released only when its noisy count
reaches
\begin{equation}
\tau_t=1+\sigma_t\,\Phi^{-1}\!\Bigl((1-\delta^{\mathrm{sup}}_t)^{1/c_t}\Bigr),
\label{eq:threshold}
\end{equation}
then, for every document, the probability that any item contributed only by
that document is released is at most $\delta^{\mathrm{sup}}_t$.
\end{lemma}
\begin{proof}
A document contributes at most $c_t$ items that appear in no other document, each with count one before noise. By \cref{eq:threshold}, each such item
survives the threshold with probability $1-(1-\delta^{\mathrm{sup}}_t)^{1/c_t}$.
The noise is independent across items, so all of them are suppressed with
probability at least $(1-\delta^{\mathrm{sup}}_t)^{c_t/c_t}=1-\delta^{\mathrm{sup}}_t$.
\end{proof}

\textit{Proof of Proposition~\ref{prop:pipeline}.}
By GDP composition (\cref{eq:composition}) and \cref{eq:gdp-conversion}, the
Gaussian releases are $(\varepsilon,\delta_{\mathrm G})$-DP. By
\cref{lem:app-support-suppression}, each threshold releases an item unique to
one document with probability at most $\delta^{\mathrm{sup}}_t$, so all
$n_{\mathrm{sup}}$ thresholds together release such an item with probability
at most $\delta-\delta_{\mathrm G}$ (\cref{eq:delta-split}). Adding this probability to $\delta_{\mathrm G}$
gives $(\varepsilon,\delta)$-DP
\citep{wilson2019differentiallyprivatesqlbounded}. The synthetic corpus is
generated only from these outputs, so it is also $(\varepsilon,\delta)$-DP by
post-processing. \hfill$\square$
\begin{table}[t]
\centering
\caption{\textbf{Fidelity of private utility scores.} The private scores
closely preserve the ranking of candidates, with a Spearman rank correlation of
atleast $0.9$ with the exact scores. Regret is the gap in exact score between the
candidate selected by the private scores and the best candidate.}
\label{tab:score-fidelity}

\footnotesize
\setlength{\tabcolsep}{2pt}
\renewcommand{\arraystretch}{1.15}

\begin{tabular*}{\columnwidth}{
    @{\extracolsep{\fill}} l c c c @{\hspace{8pt}} c c c @{}
}
\toprule
& \multicolumn{3}{c}{\textbf{Spearman} $\rho\uparrow$}
& \multicolumn{3}{c}{\textbf{Regret} $\downarrow$} \\
\cmidrule(lr){2-4}\cmidrule(l){5-7}
\textbf{Objective}
& $\varepsilon=2$ & $\varepsilon=4$ & $\varepsilon=8$
& $\varepsilon=2$ & $\varepsilon=4$ & $\varepsilon=8$ \\
\midrule

\textbf{Embedding}
& 0.932 & 0.956 & 0.971 & 0.0164 & 0.0097 & 0.0059 \\

\textbf{Transcript}
& 0.940 & 0.970 & 0.992 & 0.0264 & 0.0382 & 0.0278 \\

\textbf{Topic}
& 0.900 & 0.909 & 0.911 & 0.064 & 0.052 & 0.026 \\

\bottomrule
\end{tabular*}
\end{table}
\section{Privacy of Pipeline Search}
\label{app:search-accounting}

In this section we further elaborate on the details of the privacy accounting for the search
procedures in \cref{sec:pipeline-search}. Fixed-count search follows directly from GDP composition \citep{dong2019gaussiandifferentialprivacy}. Independent randomized search uses the truncated negative binomial construction \citep{papernot2022hyperparameter} and the approximate-DP bound 
\citep{koskela2024privacyprofilesprivateselection}. Adaptive search
adopts the bounded-proposal framework ~\citep{wang2023dphypoadaptiveprivatehyperparameter}. The authors in the work use it for pure DP. We adapt the adaptive search to our approximate-DP setup and prove it in \cref{app:adaptive-proof}. Both randomized procedures draw the number of candidates from
the truncated negative binomial distribution
\citep{papernot2022hyperparameter} and share the setup and conditions in
\cref{app:tnb}.

\paragraph{Randomized Search: Setup and Conditions}
\label{app:tnb}

We write $(\varepsilon,\delta)$ for the budget of the complete search on $D$ and $(\varepsilon_c,\delta_c)$ for the budget of a single candidate run, which the pipeline accountant enforces (\cref{app:accounting}). Candidates are scored against the private validation estimates $\widetilde V$
(\cref{sec:private-utility}), so scoring and selecting is
post-processing. For both randomized procedures, the bounds in
\cref{eq:indep-cost,eq:search-bound} require that $K$ is drawn independently of the data, and only the highest-scoring pipeline and its synthetic corpus are released. 

\paragraph{Number of candidates.}
For the truncated negative binomial distribution in \cref{eq:tnb} with $\eta>0$, the expected number of candidates is
\[
m=\mathbb E[K]=\frac{\eta(1-\gamma)}{\gamma\,(1-\gamma^{\eta})}.
\]
We fix $m$ and $\eta$ and solve for $\gamma$; $\eta=1$ gives the geometric
distribution of \citet{liu2019private}, with $m=1/\gamma$. In our experiments, $m=60$ and $\eta=2.0887$ so that the search evaluates more than $10$ candidates with probability at least $0.95$, which gives $\gamma=0.0337$. The proposal bounds for adaptive search $(c,C)$ are set as $(0.8,1.2)$ at $\varepsilon\in\{4,8\}$ and 
    $(0.9,1.1)$ at $\varepsilon=2$.

\subsection{Adaptive Randomized Search}
\label{app:bounded-search}
Independent search draws every candidate from a fixed public proposal distribution $\pi_0$, without using the scores of earlier candidates. Adaptive
search instead lets the proposal $\pi_j$ for  candidate $j$ depend on the history $h_j$ of earlier candidates and their scores. To keep the search private, we follow \citet{wang2023dphypoadaptiveprivatehyperparameter} and bound how far the proposal can move from $\pi_0$, requiring for every history $h_j$, every value of $K$, and every pipeline $r\in\mathcal R$ that
\begin{equation}
c\,\pi_0(r)\;\le\;\pi_j(r\mid h_j)\;\le\;C\,\pi_0(r),
\label{eq:app-proposal-bounds}
\end{equation}
for fixed constants $0<c\le1\le C<\infty$. Under this condition, the authors prove pure-DP and RDP guarantees. Support thresholding makes our setup approximate DP, so we prove the corresponding $(\varepsilon,\delta)$ bound in \cref{prop:search}, which reduces to their pure-DP bound when $\delta_c=0$.

\begin{proposition}[Restatement of \cref{prop:search}]
\label[proposition]{prop:app-adaptive}
Suppose every candidate run is $(\varepsilon_c,\delta_c)$-DP with respect to $D$,
the conditions of \cref{app:tnb} hold, $K$ follows the truncated negative
binomial distribution with parameters $(\eta,\gamma)$ and mean $m$, and the
proposals satisfy \cref{eq:app-proposal-bounds}. Then the search is
$(\varepsilon,\delta)$-DP with
\begin{equation}
\begin{aligned}
\varepsilon&=\varepsilon_c
+(\eta+1)\log\Bigl(e^{\varepsilon_c}+\tfrac{1-\gamma}{\gamma}\,\delta_c\Bigr) +(\eta+2)\log\frac{C}{c},\\
\delta&=mC\,\delta_c .
\end{aligned}
\label{eq:app-search-bound}
\end{equation}
\end{proposition}

\begin{proof}
\label{app:adaptive-proof}
Let $\mathcal A$ denote the search that maps $D$ to the released winner, and fix
neighboring corpora $D\simeq D'$. By \cref{def:dp}, it suffices to find
$\varepsilon$ and $\delta$ such that, for every measurable set $E$ of outputs,
\[
\Pr\bigl[\mathcal A(D)\in E\bigr]
\le e^{\varepsilon}\Pr\bigl[\mathcal A(D')\in E\bigr]+\delta ,
\]
and to show that they equal \cref{eq:app-search-bound}. Writing $a_P$ and $a_Q$
for the densities of $\mathcal A(D)$ and $\mathcal A(D')$, this condition is
equivalent to
\[
\int\bigl(a_P-e^{\varepsilon}a_Q\bigr)_+\le\delta ,
\]
where $(x)_+=\max\{x,0\}$. Under adaptive search the distribution of the winner
cannot be computed directly, since each candidate depends on the earlier ones.
We therefore first state the guarantee of a single candidate (Step~1), then
derive an upper bound on the probability that a given output wins on $D$ and a
lower bound on the probability that it wins on $D'$ (Step~2), and finally
compare the two bounds, which yields $\varepsilon$ and $\delta$ (Step~3).

\textbf{Step 1: the guarantee of a single candidate.}
Consider one candidate drawn as in independent search: a pipeline is sampled
from $\pi_0$ and executed, producing an output $y$ that consists of the
pipeline, its synthetic corpus, its score, and an independent random key. Let
$P$ and $Q$ denote the distributions of $y$ on $D$ and on $D'$, with densities
$p$ and $q$. Since the winner is the highest-ranked candidate, whether $y$ wins
depends on how likely other candidates are to rank above it. We therefore rank
outputs by score, breaking ties by the key so that the ranking is strict, and
write $T_P(y)$ and $T_Q(y)$ for the probability that a candidate drawn from $P$
or $Q$ ranks above $y$. Since a single candidate is
$(\varepsilon_c,\delta_c)$-DP, \cref{def:dp} gives, in density form and for the
event of ranking above $y$,
\begin{equation}
\begin{aligned}
\int\bigl(p-e^{\varepsilon_c}q\bigr)_+&\le\delta_c,\\
T_Q(y)&\le e^{\varepsilon_c}T_P(y)+\delta_c .
\end{aligned}
\label{eq:app-base-dp}
\end{equation}
The second inequality relates the two bounds of Step~2, and the first bounds the
total slack in Step~3.

\textbf{Step 2: bounding the probability that a given output wins.}
Adaptive proposals make the candidates depend on one another, so the probability
that a given output wins is not a product of independent probabilities. The
proposal bounds instead bound each candidate separately, for every history of
earlier candidates. By \cref{eq:app-proposal-bounds}, the output of candidate
$j$, drawn from $\pi_j$, is at most $C$ and at least $c$ times as likely as
under $P$ on $D$, and likewise under $Q$ on $D'$.

Candidate $j$ wins at $y$ if it outputs $y$ and no other candidate ranks above
$y$. On $D$, candidate $j$ outputs $y$ with likelihood at most $Cp(y)$, and every
other candidate, for any history of earlier candidates, ranks above $y$ with
probability at least $cT_P(y)$. On $D'$, the opposite bounds apply. For $K=k$,
the likelihood that candidate $j$ wins at $y$ is therefore bounded by
\begin{equation}
\begin{aligned}
\text{on } D:&\quad Cp(y)\,[1-cT_P(y)]^{k-1}\ \text{ (upper)},\\
\text{on } D':&\quad cq(y)\,[1-CT_Q(y)]_+^{k-1}\ \text{ (lower)},
\end{aligned}
\label{eq:app-win-fixed-k}
\end{equation}
where the factor $[\,\cdot\,]^{k-1}$, the probability that no other candidate
ranks above $y$, equals $1$ when $k=1$.

The number of candidates $K$ is random and is not released, so $a_P$ and $a_Q$
average over $K$. Summing over the $k$ positions at which the winner can occur
and averaging over $K$, with $F(z)=\mathbb E[z^K]$,
\begin{equation}
\begin{aligned}
a_P(y)&\le Cp(y)\,F'\bigl(1-cT_P(y)\bigr),\\
a_Q(y)&\ge cq(y)\,F'\bigl([1-CT_Q(y)]_+\bigr).
\end{aligned}
\label{eq:app-winner-density}
\end{equation}
For the truncated negative binomial distribution, $F'$ has a closed form
\citep{papernot2022hyperparameter}: with $\beta=\eta+1$ and $\xi=1-\gamma$,
\[
F'(z)=\frac{m\gamma^\beta}{(1-\xi z)^{\beta}} .
\]
Substituting into \cref{eq:app-winner-density} gives $a_P\le u_P\,p$ and
$a_Q\ge\ell_Q\,q$, where
\begin{equation}
\begin{aligned}
u_P&=\frac{Cm\gamma^\beta}{(\gamma+\xi cT_P)^\beta},\\
\ell_Q&=\frac{cm\gamma^\beta}{(\gamma+\xi CT_Q)^\beta}.
\end{aligned}
\label{eq:app-winner-bounds}
\end{equation}
If $CT_Q>1$, the lower bound in \cref{eq:app-winner-density} is
$cm\gamma^\beta q\ge\ell_Q q$, since $\gamma+\xi CT_Q>1$, so the bound on $a_Q$
holds in both cases. Moreover, $u_P\le Cm$.

\textbf{Step 3: comparing the winner on $D$ and $D'$.}
The winner's density is at most $u_P\,p$ on $D$ and at least $\ell_Q\,q$ on
$D'$. The comparison therefore splits into two factors: $p/q$, the privacy loss
of the candidate that outputs $y$, which the single-candidate guarantee bounds by
$e^{\varepsilon_c}$, and $u_P/\ell_Q$, which compares how likely it is on $D$
and on $D'$ that no other candidate ranks above $y$. With a fixed number of
candidates, this second factor would grow with $K$; averaging over the truncated
negative binomial distribution bounds it independently of $K$.

To bound $u_P/\ell_Q$, let $v=C/c$ and $b=e^{\varepsilon_c}+\xi\delta_c/\gamma$.
By the second inequality in \cref{eq:app-base-dp}, and since $c\le1\le C$ and
$e^{\varepsilon_c}\ge1$,
\[
\begin{aligned}
\gamma+\xi CT_Q
&\le\gamma+\xi C\bigl(e^{\varepsilon_c}T_P+\delta_c\bigr)\\
&\le vb\,(\gamma+\xi cT_P).
\end{aligned}
\]
Substituting into \cref{eq:app-winner-bounds},
\[
\begin{aligned}
\frac{u_P}{\ell_Q}
&=\frac{C}{c}\Bigl(\frac{\gamma+\xi CT_Q}{\gamma+\xi cT_P}\Bigr)^{\beta}
\le v\,(vb)^{\beta}\\
&=\Bigl(\frac{C}{c}\Bigr)^{\eta+2}
\Bigl(e^{\varepsilon_c}+\tfrac{1-\gamma}{\gamma}\delta_c\Bigr)^{\eta+1}.
\end{aligned}
\]
Combining the two factors, the winner's privacy loss is at most
$e^{\varepsilon_c}\cdot u_P/\ell_Q\le e^{\varepsilon}$ with
\[
\begin{aligned}
\varepsilon&=\varepsilon_c
+(\eta+1)\log\Bigl(e^{\varepsilon_c}+\tfrac{1-\gamma}{\gamma}\,\delta_c\Bigr)+(\eta+2)\log\frac{C}{c},
\end{aligned}
\]
which is the value in \cref{eq:app-search-bound}. Its three terms come from the
single candidate, from averaging over $K$, and from the proposal bounds.

It remains to bound the slack. Since $e^{\varepsilon}\ell_Q\ge
e^{\varepsilon_c}u_P$, for every output $y$,
\[
\begin{aligned}
a_P-e^{\varepsilon}a_Q
&\le u_P\,p-e^{\varepsilon}\ell_Q\,q\\
&\le u_P\bigl(p-e^{\varepsilon_c}q\bigr).
\end{aligned}
\]
Integrating the positive part and using $u_P\le Cm$ and the first inequality in
\cref{eq:app-base-dp},
\[
\begin{aligned}
\int\bigl(a_P-e^{\varepsilon}a_Q\bigr)_+
&\le Cm\int\bigl(p-e^{\varepsilon_c}q\bigr)_+\\
&\le mC\,\delta_c ,
\end{aligned}
\]
so the slack is
\[
\delta=mC\,\delta_c ,
\]
which is the value in \cref{eq:app-search-bound}. This is the condition of
\cref{def:dp} for $\mathcal A$. Exchanging $D$ and $D'$ gives the other
direction, and removing the score and key from the released output is
post-processing.
\end{proof}

\textbf{Calibration.}
\Cref{prop:app-adaptive} gives the cost of the search for a given per-candidate
budget, whereas \system\ is given the search budget $(\varepsilon,\delta)$ and
must determine the per-candidate budget. It sets $\delta_c=\delta/(mC)$ and
chooses the largest $\varepsilon_c\ge0$ such that
\begin{equation}
\begin{aligned}
&\varepsilon_c
+(\eta+1)\log\!\Bigl(e^{\varepsilon_c}+\tfrac{1-\gamma}{\gamma}\,\tfrac{\delta}{mC}\Bigr)\\
&\quad+(\eta+2)\log\frac{C}{c}\;\le\;\varepsilon .
\end{aligned}
\label{eq:app-calibration}
\end{equation}
The left-hand side increases with $\varepsilon_c$, so this is a one-dimensional
root-finding problem. If the left-hand side exceeds $\varepsilon$ already at
$\varepsilon_c=0$, the adaptation cost alone exceeds the budget and the chosen
parameters cannot be certified. Independent search uses the same calculation
with $c=C=1$.

\label{app:imp-details}
 \begin{table}[t]
\centering
\footnotesize
\setlength{\tabcolsep}{4pt}
\renewcommand{\arraystretch}{1.0}
\sisetup{detect-weight=true,detect-family=true,group-digits=false}
\caption{\textbf{WildChat across budgets.} \system\ attains the lowest topic
divergence (JS$\downarrow$) at every $\varepsilon$.}
\label{tab:wildchat-objective-budgets}
\begin{tabular*}{\columnwidth}{@{\extracolsep{\fill}}l*{3}{S[table-format=1.4]}@{}}
\toprule
Method & {$\varepsilon=2$} & {$\varepsilon=4$} & {$\varepsilon=8$} \\
\midrule
Public only  & 0.3970 & 0.3970 & 0.3970 \\
DP keywords  & 0.2525 & 0.2795 & 0.2581 \\
DP $n$-grams & 0.2243 & 0.1915 & 0.1981 \\
DP-KPS       & 0.2246 & 0.2361 & 0.2399 \\
Aug-PE       & 0.2808 & 0.2791 & 0.1947 \\
MAPLE        & 0.2608 & 0.2369 & 0.2366 \\
\midrule
\system      & \bfseries 0.2180 & \bfseries 0.1540 & \bfseries 0.1560 \\
\bottomrule
\end{tabular*}
\vspace{-2mm}
\end{table}

\begin{table}[t]
\centering
\caption{\textbf{QMSum results across privacy budgets.}
\system\ attains the highest objective $U=\mathrm{MS}-0.2\,\mathrm{FID}+0.5\,\mathrm{TS}$.}
\label{tab:qmsum-objective-budgets}
\footnotesize
\setlength{\tabcolsep}{4pt}
\renewcommand{\arraystretch}{1.0}
\sisetup{detect-weight=true,detect-family=true,group-digits=false}
\begin{tabular*}{\columnwidth}{@{\extracolsep{\fill}}l*{3}{S[table-format=1.4]}@{}}
\toprule
\textbf{Method} & {$\varepsilon=2$} & {$\varepsilon=4$} & {$\varepsilon=8$} \\
\midrule
GPT-5.4-mini
& 0.3605 & 0.3605 & 0.3605 \\
DP Keyword
& 0.4824 & 0.5100 & 0.5202 \\
DP $n$-gram
& 0.4862 & 0.4854 & 0.4848 \\
DP-KPS
& 0.4590 & 0.4635 & 0.4671 \\
Aug-PE
& 0.4914 & 0.5149 & 0.5161 \\
MAPLE
& 0.4047 & 0.3952 & 0.3966 \\
\midrule
\system
& \bfseries 0.5231 & \bfseries 0.5545 & \bfseries 0.5622 \\
\bottomrule
\end{tabular*}
\vspace{-2mm}
\end{table}

\begin{table}[!t]
\centering
\caption{\textbf{PubMed results across privacy budgets.} \system\ outperforms
every baseline at each $\varepsilon$.
The objective is $U=\mathrm{MS}-0.2\,\mathrm{FID}$, higher is better.}
\label{tab:pubmed-objective-budgets}
\footnotesize
\setlength{\tabcolsep}{4pt}
\renewcommand{\arraystretch}{1.0}
\sisetup{detect-weight=true,detect-family=true,group-digits=false}
\begin{tabular*}{\columnwidth}{@{\extracolsep{\fill}}l*{3}{S[table-format=1.4]}@{}}
\toprule
\textbf{Method} & {$\varepsilon=2$} & {$\varepsilon=4$} & {$\varepsilon=8$} \\
\midrule
GPT-5.4-mini
& 0.1224 & 0.1224 & 0.1224 \\
DP Keyword
& 0.1636 & 0.1553 & 0.1923 \\
DP $n$-gram
& 0.1749 & 0.1845 & 0.1868 \\
DP-KPS
& 0.1945 & 0.1901 & 0.1857 \\
Aug-PE
& 0.1863 & 0.1871 & 0.1909 \\
MAPLE
& 0.1860 & 0.1917 & 0.1907 \\
\midrule
\system
& \bfseries 0.2118 & \bfseries 0.2113 & \bfseries 0.2167 \\
\bottomrule
\end{tabular*}
\vspace{-2mm}
\end{table}
\begin{table*}[!t]
\centering
\small
\setlength{\tabcolsep}{3pt}
\renewcommand{\arraystretch}{1.12}
\sisetup{detect-weight=true,detect-family=true,group-digits=false}
\caption{\textbf{Search procedures across privacy budgets.} Adaptive search
leads in all but one setting, and its advantage over fixed-count search is
largest at $\varepsilon=2$ and tends to narrow as the budget grows.}
\label{tab:search-objectives-all}
\begin{tabular*}{\textwidth}{@{\extracolsep{\fill}}l *{9}{S[table-format=1.4]}@{}}
\toprule
& \multicolumn{3}{c}{\textbf{WildChat} ($U\downarrow$)}
& \multicolumn{3}{c}{\textbf{QMSum} ($U\uparrow$)}
& \multicolumn{3}{c}{\textbf{PubMed} ($U\uparrow$)} \\
\cmidrule(lr){2-4}\cmidrule(lr){5-7}\cmidrule(lr){8-10}
\textbf{Search procedure}
& {$\varepsilon=2$} & {$\varepsilon=4$} & {$\varepsilon=8$} & {$\varepsilon=2$} & {$\varepsilon=4$} & {$\varepsilon=8$} & {$\varepsilon=2$} & {$\varepsilon=4$} & {$\varepsilon=8$} \\
\midrule
Fixed ($K=30$, BO) & 0.2756 & 0.2014 & 0.1807 & 0.4913 & 0.5362 & 0.5506 & 0.1985 & 0.2055 & 0.2161 \\
Fixed ($K=30$, LLM) & 0.2947 & 0.2145 & 0.1703 & 0.5054 & 0.5344 & 0.5405 & 0.1903 & 0.2035 & 0.2074 \\
Independent & 0.2260 & 0.1725 & \bfseries 0.1411 & 0.5155 & 0.5223 & 0.5500 & 0.1974 & 0.2093 & 0.2087 \\
\midrule
Adaptive\ (BO) & \bfseries 0.2180 & \bfseries 0.1540 & 0.1560 & \bfseries 0.5231 & \bfseries 0.5545 & \bfseries 0.5622 & \bfseries 0.2118 & \bfseries 0.2113 & \bfseries 0.2167 \\
\bottomrule
\end{tabular*}
\end{table*}

\section{Private Utility Details}
\label{app:private-utility}
This section details how the summary $\widetilde V$ of the private validation corpus $V$ is released for each objective of \cref{sec:private-utility}, and how a synthetic corpus $S$ is scored against it. Each release uses the Gaussian mechanism and the objective share the budget $B$ under
GDP (\cref{eq:composition}).

\textit{Embedding Summary}
\label{app:embedding}
The embedding objective compares the content of the synthetic and private
corpora through the mean and covariance of their embeddings. Each document $v$
is mapped to an embedding $e(v)\in\mathbb R^{d}$ with unit norm, so
$\mathrm{MS}=m_S^{\top}m_V$ is the average cosine similarity between synthetic
and validation documents. To reduce the noise needed to release the covariance, we compute it after a public random projection. $V$ is then summarized by its mean embedding and the covariance of its projected embeddings,
\begin{equation}
\begin{aligned}
m_V=\frac{1}{|V|}\sum_{v\in V}e(v),\quad
C_V=\frac{1}{|V|}\sum_{v\in V}P\bigl(e(v)-m_V\bigr)\bigl(e(v)-m_V\bigr)^{\top}P^{\top},
\end{aligned}
\label{eq:embedding-stats}
\end{equation}
with $m_S$ and $C_S$ computed in the same way from $S$. The mean and covariance of $V$ are released under DP as
\begin{equation}
\begin{aligned}
\widetilde m_V=m_V+Z_m,\quad
\widetilde C_V=\Pi_{\succeq0}\bigl(M_V+Z_M-P\widetilde m_V\widetilde m_V^{\top}P^{\top}\bigr),
\end{aligned}
\label{eq:private-stats}
\end{equation}
where $M_V=\frac{1}{|V|}\sum_{v\in V}Pe(v)e(v)^{\top}P^{\top}$ is the second
moment of the projected embeddings, $Z_m$ and $Z_M$ are Gaussian noise and $\Pi_{\succeq0}$ projects onto positive semidefinite matrices. For PubMed, the budget is divided equally among the two releases.

During the search, FID is computed on the projected moments,
\[\mathrm{FID}=\bigl\|P(m_S-\widetilde m_V)\bigr\|_2^2
+\mathrm{tr}\Bigl(C_S+\widetilde C_V-2\bigl(C_S^{1/2}\widetilde C_VC_S^{1/2}\bigr)^{1/2}\Bigr),\]
and each candidate is scored by \cref{eq:utility} against $\widetilde m_V$ and
$\widetilde C_V$. 

\textit{Transcript Score}
\label{app:ts}
The transcript score compares how synthetic and private meetings are
organized. Ite (\cref{eq:ts}) compares seven structural features, namely the number of speakers, the entropy of speakers' shares of turns, the mean words per turn, the coefficient of variation of turn length, and the shares of short turns (at most $5$ words), long turns (at least $50$ words), and consecutive turns by the same speaker. Each transcript adds one count to each of the seven histograms of $V$, so the histograms are released together with $\Delta=\sqrt7$ using $20\%$ of the validation budget. The summary for MS and FID use the remaining $80\%$.

\textit{Topic Distribution}
\label{app:topic}
WildChat objective compares how the synthetic and private corpora are distributed. Deriving topics from $V$ leaks private information, so the topics are defined by $50$ random directions in embedding space. All conversation embeddings share a common component, so assigning them directly places most conversations in the same topic. We therefore center each embedding at a noisy estimate of the mean embedding of $V$ before assignment. The topic counts of $V$ are then privatized The noisy mean and the topic counts of $V$ each use half of the validation budget, with $\Delta=1/|V|$ for the mean, as embeddings have unit norm, and $\Delta=1$ for the counts, as each conversation falls into one topic. The search minimizes the Jensen--Shannon divergence $\mathrm{JS}\bigl(p(S),p(\widetilde V)\bigr)$ between the resulting topic distributions.

\section{Implementation Details}

Each baseline is executed with the full budget $B$, using the same generation and embedding models as \system\ on each dataset and, unless stated otherwise, the default hyperparameters of its original implementation. Aug-PE supports two variation operators, paraphrasing and masked filling, each with probability- or rank-based selection. We report the best in each setting, without accounting for the privacy cost of this selection. For MAPLE \citep{chien2026maplemetadataaugmentedprivate}, we omit the small set of donated examples that its original setup provides to the Aug-PE generator. These examples are not covered by the DP guarantee and provide the generator information about the private distribution, so omitting them ensures that all methods satisfy the same end-to-end guarantee.

\section*{Ethical Use of Data}
This work uses only publicly available datasets, in accordance with their licenses and intended use, and involves no new data collection or human
participants. The broader goal of this work is to advance research on privacy preserving machine learning and is intended to support the responsible use of data.

\end{document}